\documentclass[aps,prx,reprint,preprintnumbers,superscriptaddress,nofootinbib,longbibliography,floatfix]{revtex4-2}
\pdfoutput=1
\usepackage{rotating}
\usepackage{multirow}
\usepackage{array}
\usepackage{pgfplots}
\usepackage{tikzscale}
\usepackage{amsmath}
\usepackage[normalem]{ulem}
\usepackage{slashed}
\usepackage{booktabs}
\usepackage[pdftex,table,dvipsnames]{xcolor}
\usepackage{units}
\usepackage{xfrac}
\usepackage{mathtools}
\usepackage{empheq}
\usepackage[]{units}
\usepackage{multirow}
\usepackage{amssymb}
\usepackage{url}
\usepackage{comment}
\usepackage{physics}
\usepackage{color,soul}
\usepackage{bbm}
\usepackage[caption=false]{subfig}
\usepackage{hhline}
\usepackage{placeins}
\usepackage{amsmath}

\usepackage[caption=false]{subfig}
\usepackage{color}

\usepackage{tikz}
\usetikzlibrary{arrows.meta, backgrounds, calc, decorations.pathmorphing}
\usepackage{fix-cm}

\newcommand{\FS}{\fontsize{16.33}{19.59}\selectfont}
\newcommand{\FSMON}{\fontsize{12.09}{14.51}\selectfont}
\newcommand{\FSDATA}{\fontsize{11.66}{13.99}\selectfont}
\newcommand{\FSTRUTH}{\fontsize{11.26}{13.51}\selectfont}
\definecolor{omblue}{HTML}{527FC0}
\definecolor{omorange}{HTML}{D97416}
\definecolor{omgreen}{HTML}{588633}
\definecolor{omburgundy}{HTML}{800020}
\definecolor{omgold}{HTML}{B8860B}
\definecolor{ompurple}{HTML}{8066DE}
\colorlet{ink}{black!85}             % every outline, arrow and pictogram
\colorlet{panelgen}{omblue!15}       % background panels: Monte Carlo, particle level
\colorlet{panelsim}{omorange!15}     %   Monte Carlo, detector level
\colorlet{paneltruth}{omgreen!15}    %   Nature, particle level
\colorlet{paneldata}{ompurple!15}     %   Nature, detector level
\colorlet{boxgen}{omblue!32}         % boxes on the panels: a stronger tint of the panel
\colorlet{boxsim}{omorange!32}
\colorlet{boxtruth}{omgreen!32}
\colorlet{boxdata}{ompurple!32}
\colorlet{filltheta}{omgold!38}
\newcommand{\gap}[3]{\fill[#1] (#2-0.13,#3-0.13) rectangle (#2+0.13,#3+0.13);}

\definecolor{mc-green}{RGB}{180,225,180}
\definecolor{mc-blue} {RGB}{190,205,235}
\definecolor{row-mc}  {RGB}{238,248,238}
\definecolor{row-nat} {RGB}{250,248,255}
\definecolor{tGreen}  {RGB}{ 25,155, 25}
\definecolor{tRed}    {RGB}{210, 35, 35}
\definecolor{tBlue}   {RGB}{ 40, 60,210}
\definecolor{tPurple} {RGB}{140, 20,200}
\definecolor{tGold}   {RGB}{200,155,  0}

\tikzset{
  myarrow/.style={
    -{Stealth[length=5.5pt,width=4pt]}, line width=0.85pt, color=black!75},
  tk/.style={line width=0.9pt, -{Stealth[length=5pt,width=3.5pt]}},
  photon/.style={decorate,
    decoration={snake, amplitude=1.1pt, segment length=3.6pt, post length=3pt}},
}

\usetikzlibrary{arrows.meta, calc, decorations.pathmorphing}

\definecolor{mc-green}{RGB}{180,225,180}
\definecolor{mc-blue} {RGB}{190,205,235}
\definecolor{row-mc}  {RGB}{235,248,235}
\definecolor{row-det} {RGB}{232,236,250}
\definecolor{tGreen}  {RGB}{ 25,155, 25}
\definecolor{tRed}    {RGB}{210, 35, 35}
\definecolor{tBlue}   {RGB}{ 40, 60,210}
\definecolor{tPurple} {RGB}{140, 20,200}
\definecolor{tGold}   {RGB}{200,155,  0}
\definecolor{darkred} {RGB}{160,  0,  0}

\tikzset{
  myarrow/.style={-{Stealth[length=6pt,width=4.5pt]},line width=1.0pt,black!75},
  redarrow/.style={-{Stealth[length=6pt,width=4.5pt]},line width=1.1pt,darkred},
  blackdash/.style={-{Stealth[length=6pt,width=4.5pt]},line width=0.9pt,
    dashed,dash pattern=on 5pt off 3pt,black!75},
  reddash/.style={-{Stealth[length=6pt,width=4.5pt]},line width=1.0pt,
    dashed,dash pattern=on 5pt off 3pt,darkred},
  tk/.style={line width=0.9pt,-{Stealth[length=5pt,width=3.5pt]}},
  photon/.style={decorate,
    decoration={snake,amplitude=1.1pt,segment length=3.6pt,post length=3pt}},
  bbox/.style={draw=black!60,line width=0.85pt,rounded corners=6pt,
               fill=white,inner sep=9pt,align=center,
               font=\sffamily\bfseries\normalsize},
  gbbox/.style={bbox,fill=mc-green!70},
  bbbox/.style={bbox,fill=mc-blue!60},
}

\usepackage{amsfonts, amsmath, amssymb, amsthm}
\usetikzlibrary{positioning,calc,arrows.meta,fit,shapes,backgrounds, shapes.symbols,decorations.markings
}

\usepackage{hyperref}
\usepackage{cleveref}
\hypersetup{
  colorlinks=true,
  citecolor=blue,
  linkcolor=blue,
  urlcolor=blue
}

\theoremstyle{remark}

\newcommand{\qt}{\tilde{q}}

\newcommand{\resultGaussThetaTrue}{1.50}
\newcommand{\resultGaussThetaMC}{1.00}
\newcommand{\resultCMSthetaTrue}{1.70}
\newcommand{\resultCMSthetaMC}{1.00}

\usepackage{color}
\definecolor{darkred}{rgb}{1.0,0.1,0.1}
\definecolor{darkgreen}{rgb}{0.1,0.7,0.1}
\definecolor{darkblue}{rgb}{0.1,0.1,1.0}
\definecolor{darkpurple}{rgb}{0.6,0.0,0.5}

\begin{document}

\title{Simultaneous Parameter Estimation and Unbinned Unfolding without Iterating}

\author{Umar Sohail Qureshi}
\email{uqureshi@cern.ch}
\affiliation{Department of Physics, Stanford University, Stanford, CA 94305, USA}
\affiliation{Fundamental Physics Directorate, SLAC National Accelerator Laboratory, Menlo Park, CA 94025, USA}
\affiliation{Department of Particle Physics and Astrophysics, Stanford University, Stanford, CA 94305, USA}

\author{Benjamin Nachman}
\email{nachman@stanford.edu}
\affiliation{Fundamental Physics Directorate, SLAC National Accelerator Laboratory, Menlo Park, CA 94025, USA}
\affiliation{Department of Particle Physics and Astrophysics, Stanford University, Stanford, CA 94305, USA}

\author{Ayodele Ore}
\email{ore@thphys.uni-heidelberg.de}
\affiliation{Institut f\"ur Theoretische Physik, Universit\"at Heidelberg, Germany}

\author{Tilman Plehn}
\email{plehn@uni-heidelberg.de}
\affiliation{Institut f\"ur Theoretische Physik, Universit\"at Heidelberg, Germany}
\affiliation{Interdisciplinary Center for Scientific Computing (IWR), Universit\"at Heidelberg, Germany}

\begin{abstract}
Machine learning-based unbinned, high-dimensional cross-section measurements are gaining momentum in particle physics. The high dimensionality of these measurements offers an opportunity to constrain systematic uncertainties in the detector response directly from the data being unfolded. Realizing this opportunity requires simultaneously estimating the particle-level distribution and the parameters governing the detector response, as demonstrated with Profile \textsc{OmniFold}. In this study, we explore a complementary strategy based on two non-iterative unfolding methods. The Reweighting Adversarial Network (RAN) and Adversary-free Unfolding SanS Iteration or Emulation (AUSSIE) formulate unbinned unfolding as a single optimization problem, providing a natural framework for incorporating nuisance parameters. We introduce Profile RAN and Profile AUSSIE, to simultaneously optimize the particle-level distribution and detector response parameters. Both incorporate the nuisance parameter as a trainable variable that is optimized jointly with the particle-level distribution under gradient descent. We evaluate them on Gaussian toy data and on jets from CMS Open Data. We compare their performance with Profile \textsc{{OmniFold}} and demonstrate significant improvements over their respective fixed-response counterparts when the detector response is mis-specified. Together, these methods expand the methodological toolkit for exploiting the constraining power of data in unbinned, high-dimensional cross-section measurements.
\end{abstract}

\maketitle

\tableofcontents

\section{Introduction}
\label{sec:intro}

Differential cross-sections measured with a detector are distorted
relative to the underlying physical distribution due to finite resolution, acceptance, and reconstruction inefficiencies. All of these effects smear and shift the true distributions. Inverting these distortions to recover the particle-level distribution from the detector-level measurement, known as unfolding or deconvolution, is essential for comparing measurements between experiments and with theoretical predictions. In particle physics, the detector response is defined through a complex simulation, making simulation-based inference methods the natural framework~\cite{Cranmer:2019eaq}.

\begin{figure}[t]
\resizebox{0.975\linewidth}{!}{\begin{tikzpicture}[font=\rmfamily\Large,line cap=round,line join=round,>=Stealth]
\definecolor{prblue}{HTML}{527FC0}
\definecolor{prorange}{HTML}{D97416}
\definecolor{prgreen}{HTML}{588633}
\definecolor{prpurple}{HTML}{8066DE}
\colorlet{ink}{black!85}
\colorlet{panelgen}{prblue!15}
\colorlet{panelsim}{prorange!15}
\colorlet{paneltruth}{prgreen!15}
\colorlet{paneldata}{prpurple!15}
\colorlet{boxgen}{prblue!32}
\colorlet{boxsim}{prorange!32}
\colorlet{boxtruth}{prgreen!32}
\colorlet{boxdata}{prpurple!32}
\tikzset{
  response/.style={-{Stealth[length=6pt,width=5pt]},line width=1.0pt,ink},
  beam/.style={-{Stealth[length=7pt,width=7pt]},line width=3pt,black!40},
  particle/.style={-{Stealth[length=4.3pt,width=3.3pt]},line width=0.9pt},
  samplelabel/.style={font=\rmfamily\Large,align=center},
  level/.style={font=\rmfamily\Large},
  row/.style={level,rotate=90},
  note/.style={font=\rmfamily\Large,align=center}
}
% ---- background panels: Monte Carlo / Nature x particle / detector level (equal areas) ----
\fill[panelgen] (-0.10,4.15) rectangle (5.75,8.15);
\fill[panelsim] (5.75,4.15) rectangle (11.60,8.15);
\fill[paneltruth] (-0.10,0.15) rectangle (5.75,4.15);
\fill[paneldata] (5.75,0.15) rectangle (11.60,4.15);

% ---- headers ----
\node[level] at (2.075,8.65) {Particle Level};
\node[level] at (9.425,8.65) {Detector Level};
\node[row] at (-0.49,6.15) {Monte Carlo};
\node[row] at (-0.49,2.15) {Nature};

% ---- Generation (Monte Carlo, particle level): blue monitor with a particle spray ----
\draw[ink,line width=1.05pt,fill=boxgen] (0.150,5.00) rectangle (4.000,7.85);
\draw[ink,line width=1.05pt,fill=boxgen] (1.885,5.00) rectangle (2.265,4.62);
\draw[ink,line width=1.05pt,fill=boxgen] (1.125,4.40) rectangle (3.025,4.62);
\node[samplelabel] at (2.075,7.37) {Generation $q(x)$};
\begin{scope}[shift={(0.657,5.46)},scale=1.55]
  \foreach \x/\y in {0.98/0.86,1.28/0.91,1.55/0.86,1.75/0.66,1.57/0.41,1.83/0.18,1.55/-0.07}{
    \draw[particle,ink] (0,0) -- (\x,\y);
  }
\end{scope}

% ---- Simulation (Monte Carlo, detector level): orange monitor with tracks and deposits ----
\draw[ink,line width=1.05pt,fill=boxsim] (7.500,5.00) rectangle (11.350,7.85);
\draw[ink,line width=1.05pt,fill=boxsim] (9.235,5.00) rectangle (9.615,4.62);
\draw[ink,line width=1.05pt,fill=boxsim] (8.475,4.40) rectangle (10.375,4.62);
\node[samplelabel] at (9.425,7.37) {Simulation $q(y)$};
\begin{scope}[shift={(8.367,5.67)},xscale=1.45,yscale=1.40]
  \draw[ink,line width=1.1pt] (0,0) .. controls (0.43,0.34) and (0.42,0.67) .. (0.39,0.91);
  \draw[ink,line width=1.1pt] (0,0) .. controls (0.54,0.25) and (0.88,0.10) .. (1.12,-0.23);
  \draw[ink,line width=1.1pt] (0,0) .. controls (0.52,0.44) and (1.02,0.31) .. (1.46,0.06);
  \foreach \x/\y in {0.84/0.78,1.30/0.70,1.25/0.32}{
    \fill[ink,rotate around={28:(\x,\y)}] (\x-0.085,\y-0.085) rectangle (\x+0.085,\y+0.085);
  }
\end{scope}

% ---- Truth (Nature, particle level): green cloud with a particle spray ----
\begin{scope}[shift={(2.075,2.15)},scale=0.80]
\begin{scope}[shift={(-9.0,-5.89)}]
\path[draw=ink,line width=0.9pt,fill=boxtruth]
  (7.20,4.65) .. controls (6.70,4.64) and (6.65,5.12) .. (6.92,5.37)
  .. controls (6.55,5.80) and (6.88,6.24) .. (7.25,6.20)
  .. controls (7.09,7.00) and (7.60,7.45) .. (8.10,7.23)
  .. controls (8.47,7.74) and (8.91,7.65) .. (9.12,7.32)
  .. controls (9.46,7.76) and (10.02,7.51) .. (10.09,7.17)
  .. controls (10.68,7.43) and (11.05,6.94) .. (10.87,6.35)
  .. controls (11.44,6.12) and (11.32,5.50) .. (10.95,5.28)
  .. controls (11.30,4.83) and (10.82,4.37) .. (10.40,4.52)
  .. controls (10.15,4.08) and (9.62,4.06) .. (9.33,4.40)
  .. controls (8.97,4.02) and (8.45,4.15) .. (8.28,4.49)
  .. controls (7.78,4.18) and (7.28,4.23) .. cycle;
\node[samplelabel] at (9.0,6.80) {Truth $p(x)$};
\begin{scope}[shift={(8.358,5.08)},scale=1.20]
  \draw[beam] (-0.78,0.65) -- (-0.07,0.06);
  \draw[beam] (0.65,-0.62) -- (0.06,-0.06);
  \foreach \x/\y in {1.15/1.0,1.50/1.03,1.78/0.95,1.80/0.74,1.55/0.48,1.85/0.22,1.55/-0.08}{
    \draw[particle,ink] (0,0) -- (\x,\y);
  }
\end{scope}
\end{scope}
\end{scope}

% ---- Data (Nature, detector level): rounded box with tracks and a segmented calorimeter ----
\draw[ink,line width=0.85pt,fill=boxdata,rounded corners=20pt]
  (7.500,0.525) rectangle (11.350,3.775);
\node[samplelabel] at (9.425,3.30) {Data $p(y)$};
\begin{scope}[shift={(8.735,1.38)},xscale=1.00,yscale=0.92]
  \draw[beam] (-0.75,0.70) -- (-0.07,0.07);
  \draw[beam] (0.70,-0.60) -- (0.08,-0.04);
  \draw[black!85,line width=0.95pt] (0,0) .. controls (0.65,0.10) and (0.80,0.42) .. (0.72,0.94);
  \draw[black!85,line width=0.95pt] (0,0) .. controls (0.65,0.44) and (1.25,0.35) .. (1.66,-0.12);
  \draw[black!85,line width=0.95pt] (0,0) .. controls (0.55,0.20) and (0.86,-0.02) .. (1.10,-0.36);
  \foreach \a in {-18,0,18,36}{
    \foreach \r in {1.65,1.89}{
      \draw[black!65,line width=0.45pt,fill=white]
        (\a:\r) arc[start angle=\a,end angle=\a+18,radius=\r]
        -- (\a+18:\r+0.24) arc[start angle=\a+18,end angle=\a,radius=\r+0.24] -- cycle;
    }
  }
  \foreach \a/\r in {0/1.65,36/1.89,18/1.65}{
    \fill[black!70] (\a:\r) arc[start angle=\a,end angle=\a+18,radius=\r]
      -- (\a+18:\r+0.24) arc[start angle=\a+18,end angle=\a,radius=\r+0.24] -- cycle;
  }
\end{scope}

% ---- detector responses: Monte Carlo (with the nuisance) and Nature ----
\draw[response] (4.200,6.425) -- (7.300,6.425);
\node[note,anchor=south] at (5.750,6.545) {Detector\\[-2pt]Simulation};
\node[note,anchor=north] at (5.750,6.305) {$q(y|x,\theta)$\\[1pt]$\theta\sim q(\theta)$};
\draw[response] (4.200,2.15) -- (7.300,2.15);
\node[note,anchor=south] at (5.750,2.27) {Detector};
\node[note,anchor=north] at (5.750,2.03) {$p(y|x)$\\[1pt]$\theta_\text{data}$};
\end{tikzpicture}}
        \caption{The four samples used throughout this paper.
The Detector arrows denote the stochastic response that maps
particle-level events to detector-level events. Nature produces the Data at the true nuisance value $\theta_{\text{data}}$, while the Simulation uses either a nominal value or a value drawn from $q(\theta)$.}
\label{fig:datasets}
\end{figure}
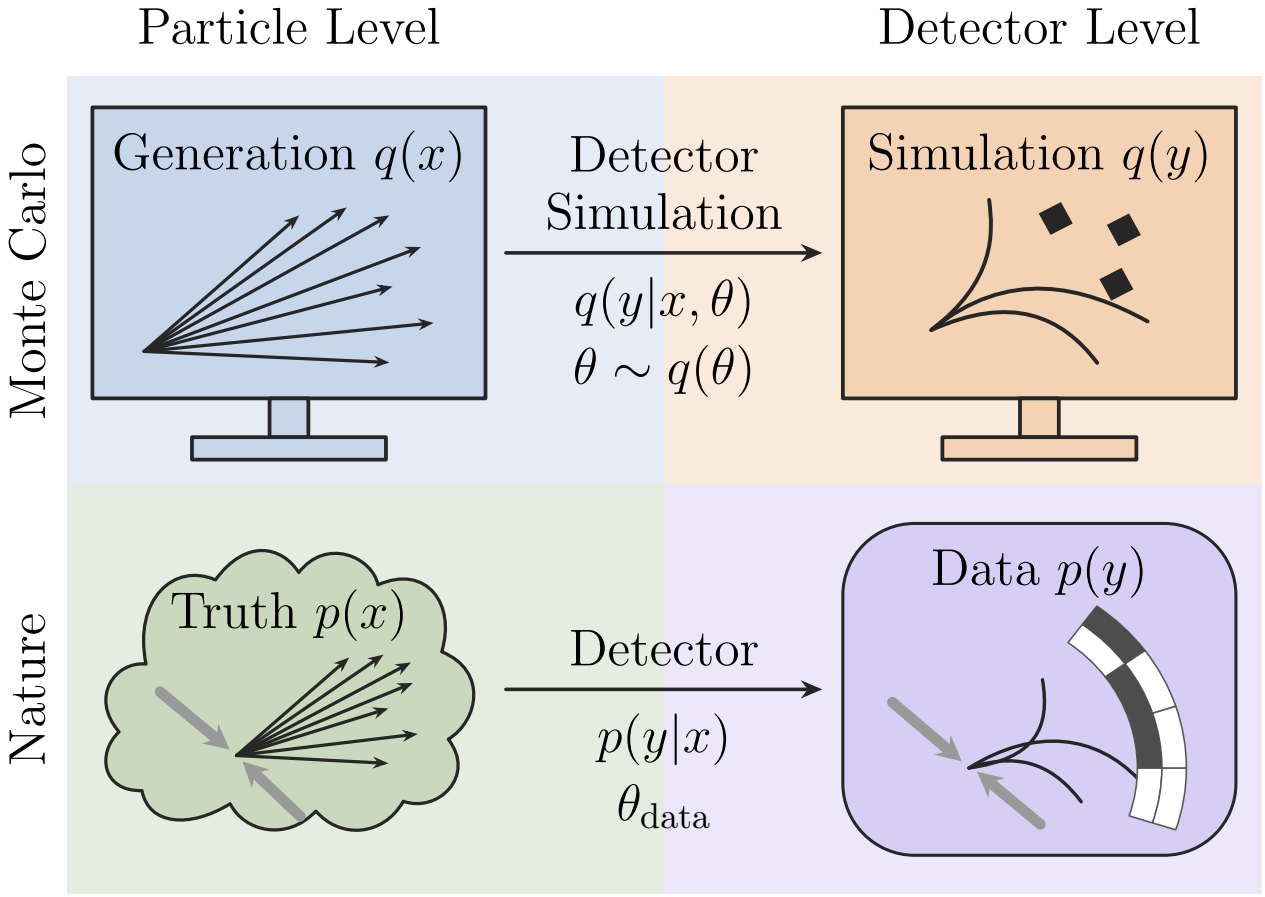

We define unfolding in terms of four distributions or samples, as illustrated in Fig.~\ref{fig:datasets}~\cite{Andreassen:2019cjw,Bellagente:2019uyp,Plehn:2022ftl}. Nature provides a particle-level Truth together with its detector-level Data. The simulation provides paired particle-level Generation and detector-level Simulation events. Unfolding estimates the Truth, which corresponds to the Data at the detector level assuming a forward model that links the Generation to the Simulation dataset.

Modern machine learning (ML) allows us to unfold a large number of dimensions such that binnings and observables can be chosen after the measurement, increasing the breadth and longevity of particle physics results~\cite{Arratia:2021otl, Huetsch:2024quz,Canelli:2025ybb}. Classifier-based unfolding, originally proposed as \textsc{OmniFold}~\cite{Andreassen:2019cjw,Andreassen:2021zzk}, has been employed for many differential cross section measurements and studies across experiments including ATLAS~\cite{ATLAS:2024xxl,ATLAS:2025qtv,ATLAS:2026gtb}, CMS~\cite{Komiske:2022vxg,CMS:2025sws}, LHCb~\cite{LHCb:2022rky}, H1~\cite{H1:2021wkz,H1:2023fzk, H1:2024mox,h1_full_phase_space}, STAR~\cite{Song:2023sxb,Pani:2024mgy}, T2K~\cite{Huang:2025ziq}, ALEPH~\cite{Electron-PositronAlliance:2025nbl}, and Pierre Auger~\cite{Kvita:2025lwc}. Generative unfolding generates particle-level events based on detector-level events using conditional generative networks~\cite{Datta:2018mwd,Bellagente:2019uyp,Bellagente:2020piv,Howard:2021pos,Backes:2022sph,Ackerschott:2023nax,Shmakov:2023kjj,Shmakov:2024gkd,Pazos:2024nfe,Favaro:2025psi,Butter:2025mek,Petitjean:2025tgk,Villadamigo:2026pku}, distribution mapping~\cite{Diefenbacher:2023wec,Butter:2023ira,
Butter:2024vbx}, or surrogates of the forward simulation to adjust the particle-level distribution to best reproduce the observed data~\cite{Alanazi:2020jod,Vandegar:2020yvw,Butter:2025via}.

One approach we will follow in this paper is the Reweighting Adversarial Network (RAN)~\cite{Qureshi:2026oiv,Desai:2025uex}, which eliminates the expectation-maximization (EM) iteration in \textsc{OmniFold}. Rather than employing a sequence of classifiers, RAN optimizes a single particle-level reweighting function, the generator, in a min-max game, analogous to a GAN~\cite{Goodfellow:2014upx,Erdmann:2018kuh,Butter:2019cae,Alanazi:2020jod,Erdmann:2020tpv,Chan:2023tbf,Chan:2023ume,Bierlich:2023zzd,Desai:2024yft}, against a detector-level critic that estimates the Wasserstein distance~\cite{Arjovsky:2017fjr} between the reweighted Simulation and the Data. RAN operates in a single pass and avoids the heuristic stopping criterion in EM-based methods. RAN can be thought of as generalizing the Moment Unfolding framework~\cite{Desai:2024yft,Sharp_2015,Jaynes:1957zza,Jaynes:1957zz,Assi:2025ibi,Assi:2026tfh} from a finite set of moments to the full phase space. Optimal-transport formulations related to the RAN critic have also been explored for reweighting and unfolding~\cite{Pan:2024rfh,Craig:2026caw}.

Alternatively, we follow AUSSIE~\cite{Ore:2026qgp}, which also avoids iterations. It uses a single pretrained detector-level classifier that fixes the target density ratio, and a particle-level reweighting function trained to satisfy a folded consistency condition. This avoids the EM loop and the min-max optimization.

A common assumption underlying \textsc{OmniFold}, RAN, and AUSSIE is that the simulation reproduces the detector response exactly. This assumption holds only approximately. The simulated response generally depends on one or more nuisance parameters that can themselves be constrained by the observed data. The conventional approach to mitigate the corresponding bias is repeating the unfolding for many systematic variations of the response. While this works in practice, it is computationally expensive and does not allow the data to improve the accuracy through fitting the nuisance parameters. Profile \textsc{OmniFold}~\cite{Zhu:2025uyn,Zhu:2024drd} recently extended the iterative \textsc{OmniFold} method to simultaneously profile (nuisance) parameters alongside the unbinned cross section measurement.

We introduce two complementary approaches to unfolding with nuisance parameters: Profile RAN and Profile AUSSIE. Both use a learned response-kernel ratio to correct the Simulation response, similarly to Profile \textsc{OmniFold}. We capitalize on their non-iterative nature by adding the nuisance as a trainable parameter and optimizing simultaneously with the unfolded distribution using gradient descent. This allows RAN and AUSSIE to unfold and profile in one training procedure, without an outer EM unfolding loop and without fixing a search grid. Our two methods differ in how they assess detector-level agreement and update the nuisance parameters. Profile RAN retains the generator-critic game of RAN, while Profile AUSSIE uses a fixed detector-level classifier. The Wasserstein comparison in Profile RAN remains defined even for disjoint detector-level supports, whereas Profile AUSSIE requires a well-estimated detector-level density ratio. Throughout, `non-iterative' refers to the absence of the outer EM unfolding loop; optimization of the networks and nuisances still involves repeated updates.

This paper is organized as follows. Section~\ref{sec:reweighting} provides an overview of ML-based unfolding. Section~\ref{sec:response-correction} introduces the response correction shared by all profiled methods.  We review Profile \textsc{OmniFold} in Section~\ref{sec:profile-omnifold}, introduce gradient-based profiling in~\ref{sec:profile-gradient}, and develop Profile RAN and Profile AUSSIE in Sections~\ref{sec:profileran} and~\ref{sec:profile-aussie}. Sections~\ref{sec:gauss} and~\ref{sec:cms} compare both methods with their fixed-response counterparts and Profile \textsc{OmniFold} on a Gaussian toy dataset and simulated CMS Open Data jets. We conclude in Section~\ref{sec:discussion} and collect supplementary material in App.~\ref{app:extra} and detailed derivations in App.~\ref{app:proofs}.

\section{ML-based Unbinned Unfolding}
\label{sec:reweighting}

Denoting the particle-level truth observable by $x$ and its
reconstructed counterpart by $y$, the unfolding objective is to estimate the density of $x$ from a sample of
$y$ values. The two densities are related by
\begin{align}
\label{eq:fredholm}
p(y) = \int k(y,x)\,p(x)\,\dd x \; ,
\end{align}
in which the kernel $k(y,x)$ encodes the detector response. Up to efficiency effects, it is the conditional density of the reconstructed value given the truth, $k(y,x) = p(y| x)$. Because the detector may destroy information, unfolding constitutes an ill-posed inverse problem. Solutions of Eq.~\eqref{eq:fredholm} have been studied extensively~\cite{Vardi_1985,DAgostini:1994fjx,Cowan:2002in,Blobel:2011fih,Blobel_2013,Brenner:2019lmf}.

\subsection{OmniFold}
\label{sec:omnifold}

\textsc{OmniFold}~\cite{Andreassen:2019cjw,Andreassen:2021zzk} builds on paired simulation $q(x,y)$ and observed detector-level Data $p(y)$. In terms of a reweighting function  $\nu(x)$ acting on the Generation density $q(x)$, the unfolded data will be given through the target ratio
\begin{align}
\nu^{*}(x)= \frac{p(x)}{q(x)} \; .
\end{align}
\textsc{OmniFold} assumes that the forward response is accurately
described by a known $q(y| x)=p(y| x)$. In the limit of infinite sample size and Bayes-optimal density-ratio estimators, it is an EM algorithm~\cite{Dempster_1977,Wu_1983,Vardi_1985,kuusela2012} maximizing
\begin{align}
\label{eq:of-loglik}
\int p(y) \log\!\left(\int p(y| x)\,\nu(x)\,q(x)\,\dd x\right) \dd y \; ,
\end{align}
under $\int\nu(x)q(x)\, \dd x=1$. It is implemented as two alternating classifier-estimated reweightings:
\begin{enumerate}
\item Detector-level ratio
\begin{align}
 r^{(k)}(y)&= \frac{p(y)}{\qt^{(k)}(y)} \notag \\
 \quad \text{with} \quad
 \qt^{(k)}(y)&=\int\nu^{(k)}(x)q(x,y)\,\dd x
 \label{eq:omni_step1}
\end{align}
\item Particle-level update
\begin{align}
\nu^{(k+1)}(x) &= \nu^{(k)}(x)\, \frac{\qt^{(k)}(x)}{q(x)} \notag \\
\quad \text{with} \quad
\qt^{(k)}(x) &=\int r^{(k)}(y)q(x,y)\,\dd y
\end{align}
\end{enumerate}
This design entails a few limitations. First, two networks are trained per iteration, leading to a significant computational effort~\cite{DeLuca:2025ruv,Mikuni:2025tar,Mikuni:2024qsr}. Second, the number of iterations is not known a priori, and the stopping criterion is a heuristic balancing bias and variance. Finally, because the detector-level step contrasts the Simulation with the Data, the method requires the two detector-level distributions to overlap.

\subsection{RAN}
\label{sec:ran}

RAN~\cite{Qureshi:2026oiv} eliminates the iterative structure of \textsc{OmniFold}. As in \textsc{OmniFold}, a reweighting function $\nu(x)$ acts on $q(x)$, but it is now a single neural network encoding the reweighted particle-level density as
\begin{align}
\label{eq:ran-reweight}
\qt(x) = \nu(x)\,q(x)
\quad \text{with} \quad
\nu(x) = \frac{L\big(g(x;\beta)\big)}{\widehat P} \; ,
\end{align}
with $g(x;\beta)$ the trainable generator with parameters $\beta$ and $L$ a positive-definite activation whose output is clipped to $[0,10]$. The normalization $\widehat P$ is the mean of the clipped generator outputs over the simulated events of each minibatch. This way, the weights are normalized to unit mean over the Simulation.

Since each simulated $x_i$ is paired with a reconstructed $y_i$, reweighting $q(x)\!\to\!\qt(x)$ induces a corresponding reweighting $q(y)\!\to\!\qt(y)$ at the detector level. For the correct $\beta$, $\qt(y)$ reproduces the Data $p(y)$, as measured by the  Wasserstein-1 distance~\cite{Kolouri_2017,Villani_2009,Rubner:2000set}
\begin{align}
\label{eq:w1-primal}
W_1(\qt,p) = \inf_{\gamma \in \Pi(\qt,p)}
\int \lVert u - v \rVert \, \dd\gamma(u,v) \; ,
\end{align}
with the infimum over all couplings $\gamma$ of $\qt$ and $p$~\cite{Kantorovich_2006}. In contrast to the KL divergence, $W_1$ is a genuine metric and remains finite even when the two supports are disjoint, so the Simulation and the Data are not required to overlap at the detector level. Equation~\eqref{eq:w1-primal} is computationally intractable for realistic sample sizes. Defining a scalar critic function $c:\mathbb{R}^d\to\mathbb{R}$ to be $L$-Lipschitz when $\lvert c(u)-c(v)\rvert\le L\lVert u-v\rVert$ for all $u,v$, the Kantorovich-Rubinstein (KR) duality~\cite{Rachev_1985} replaces the optimization over couplings with an optimization over this critic,
\begin{align}
\label{eq:kr-dual}
W_1(\qt,p) = \sup_{\lVert c \rVert_{\text{Lip}} \le 1}
\big[\,\mathbb{E}_{u \sim \qt}\,c(u) - \mathbb{E}_{u \sim p}\,c(u)\,\big] \; .
\end{align}
We parametrize this critic as a neural network. Expressing the expectation over $\qt(y)$ as a $\nu$-weighted sum over the Simulation defines the RAN objective
\begin{align}
\label{eq:ran-objective}
\min_{\beta} \max_{\lVert c \rVert_{\text{Lip}} \le 1}
\mathcal{L}[\nu,c] =
\frac{\sum_{(x_i,y_i)\in\text{sim}} \nu(x_i)\,c(y_i)}
     {\sum_{x_i\in\text{sim}} \nu(x_i)} \notag \\
- \frac{1}{N_{\text{data}}}\sum_{y_j\in\text{data}} c(y_j) \; .
\end{align}
The inner problem trains the $1$-Lipschitz critic to maximally separate the reweighted Simulation from the Data, thereby estimating $W_1(\qt,p)$. The outer problem adjusts the generator weights to minimize that estimate.

The inverse problem is ill-posed, so an unconstrained reweighting can produce large weight fluctuations~\cite{Willoughby_1979,Kelley_1995}. RAN combines four regularization strategies~\cite{Blobel:1984ku,Cowan:1998ji}:
\begin{enumerate}
\item The activation $L$ grows only logarithmically, compressing the range of the weights.

\item The $1$-Lipschitz constraint is enforced
approximately through a gradient penalty~\cite{Gulrajani:2017kpy},
\begin{align}
\label{eq:gp}
\mathcal{L}_{\text{GP}}
&= \lambda\,
\mathbb{E}_{\widehat y}\!\left[\big(\lVert \nabla_{\widehat y}\,c(\widehat y)\rVert
- 1\big)^2\right] \notag \\
\text{with} \quad
\widehat y &= \alpha\,y_{\text{data}} + (1-\alpha)\,y_\text{sim} \; ,
\end{align}

and $\alpha \in [0,1]$ sampled uniformly. The critic maximizes $\mathcal{L}[\nu,c]-\mathcal{L}_{\text{GP}}$, with its output clamped to $[-10,10]$~\cite{Massart_2022}.

\item The generator is
pretrained to the identity, so that adversarial training begins from $\nu(x)\approx 1$ and learns only small corrections~\cite{Tikhonov:1963,Kelley_1995}.

\item Since the adversarial
term does not fix the scale of the weights, the generator loss carries a penalty on the mean and spread of the unnormalized weights
\begin{align}
\label{eq:wpen}
\mathcal{L}_\text{W} = \lambda_{\mu}\big(\langle\nu\rangle-1\big)^2
+\lambda_{\sigma}\,\text{Var}(\nu),
\end{align}
with the mean and variance taken over the simulated events of the minibatch. The generator then minimizes $\mathcal{L}[\nu,c]+\mathcal{L}_{\text{W}}$.
\end{enumerate}

\subsection{AUSSIE}
\label{sec:aussie}

AUSSIE (Adversary-free Unfolding SanS Iteration or Emulation)~\cite{Ore:2026qgp} avoids the EM loop of \textsc{OmniFold} and the min-max game of RAN. Like \textsc{OmniFold}, it phrases unfolding in terms of density ratios. Defining the detector-level ratio and the particle-level ratio target  as
\begin{align}
r(y) = \frac{p(y)}{q(y)}
\qquad \text{and} \qquad
\nu^*(x) = \frac{p(x)}{q(x)}
\end{align}
the forward relation Eq.~\eqref{eq:fredholm} can be written as
\begin{align}
    r(y) = \int q(x | y)\, \nu^*(x)\, \dd x \; .
    \label{eq:aussie-target}
\end{align}
Any $\nu$ satisfying Eq.~\eqref{eq:aussie-target} reweights the Generation to a particle-level density whose induced detector-level distribution reproduces the Data.

AUSSIE solves Eq.~\eqref{eq:aussie-target} in two steps. First, it trains a classifier between the Data and the Simulation
\begin{align}
  r_\psi(y) \approx r(y) \; ,
\end{align}
exactly as in the first \textsc{OmniFold} step. Second, the reweighting function $\nu_\phi(x)$ is trained on paired simulated events through the maximum-likelihood-classifier (MLC) functional~\cite{DAgnolo:2018cun,Nachman:2021yvi},
\begin{align}
    \mathcal{L}_{\text{MLC}}[r_\psi, \nu_\phi]
    = \int \dd x\, \dd y \; q(x, y)
    \Big[ r_\psi(y) - \nu_\phi(x) \log r_\psi(y) \Big].
    \label{eq:aussie-mlc}
\end{align}
The functional derivative of Eq.~\eqref{eq:aussie-mlc} with respect to the detector-level function vanishes everywhere exactly when Eq.~\eqref{eq:aussie-target} holds,
\begin{align}
    \begin{aligned}
        G_{\psi,\phi}(y)
    &\equiv \frac{\delta \mathcal{L}_{\text{MLC}}}{\delta r_\psi(y)}\\
    &= q(y) \left[ 1 - \frac{1}{r_\psi(y)} \int q(x | y)\, \nu_\phi(x)\, \dd x \right].
    \end{aligned}
    \label{eq:aussie-grad}
\end{align}

Keeping the classifier $r_\psi$ frozen, AUSSIE trains $\nu_\phi$ so that $G_{\psi,\phi}(y)=0$. This is implemented by minimizing the Reproducing Kernel Hilbert Space (RKHS) norm of the functional gradient
\begin{align}
%    \| G_{\psi,\phi} \|_{\mathcal{H}}^2
  %    =
  \int \dd y\, \dd y' \; G_{\psi,\phi}(y)\, K(y, y')\, G_{\psi,\phi}(y') \; ,
    \label{eq:aussie-rkhs}
\end{align}
where $K$ is a kernel coupling pairs of detector-level events. For a positive-definite $K$, Eq.~\eqref{eq:aussie-rkhs} is zero only when $G_{\psi,\phi}$ vanishes point-wise, so its minimization enforces the unfolding condition. In Ref.~\cite{Ore:2026qgp}, two implementations are proposed:
\begin{enumerate}
\item An analytic Gaussian kernel for which Eq.~\eqref{eq:aussie-rkhs} reduces to a double expectation over paired particle-detector samples,
\begin{align}
    \label{eq:aussie-gauss}
    \phantom{hallo}
    \mathcal{L}_{\text{AUSSIE}}&[\nu_\phi]
    = \mathbb{E}_{q(x,y)\, q(x',y')} \\
    &\left[
    \left( 1 - \frac{\nu_\phi(x)}{r_\psi(y)} \right)
    K(y, y')
    \left( 1 - \frac{\nu_\phi(x')}{r_\psi(y')} \right)
    \right] \; . \notag
\end{align}
It is computationally efficient but introduces a scale hyperparameter.
\item An automatic-differentiation variant that minimizes the norm of the parameter gradient $\nabla_\psi \mathcal{L}_{\text{MLC}}$. This is equivalent to Eq.~\eqref{eq:aussie-rkhs} with $K$ as the Neural Tangent Kernel of $r_\psi$. It is hyperparameter-free and inherits the symmetries of the classifier architecture, at a higher computational cost.

\end{enumerate}

\section{Imperfect Simulation}
\label{sec:response-correction}

We now include nuisance parameters $\theta$ to soften the unjustified assumption that the simulation reproduces the detector response exactly, turning Eq.~\eqref{eq:fredholm} into
\begin{align}
\label{eq:forward-nuisance}
p(y) = \int k_\theta(y,x)\,p(x)\, \dd x \; ,
\end{align}
with a $\theta$-dependent kernel. The unfolding problem is then to estimate $\theta$ in addition to $p(x)$, to avoid a bias from a mis-specified $\theta$.

We start with corrected simulation response.
\begin{align}
    w(y,x,\theta) &= \frac{q(y|x,\theta)}{q(y|x)}  \notag \\
    \text{with} \quad
    q(y|x) &= \int q(y|x,\theta)q(\theta)~\dd\theta \; .
\label{eq:qprior}
\end{align}
It uses a simulated dataset with $\theta$ drawn from $q(\theta)$ rather than fixing a nominal value. The idea behind profiled unfolding is that the detector-level distribution implied by the unfolding network is governed by the effective weight
\begin{align}
\label{eq:effweight}
\nu(x) \, w(y,x,\theta) \; .
\end{align}
The reweighted Simulation density, for instance the one given in Eq.~\eqref{eq:omni_step1} then becomes
\begin{align}
\label{eq:qtilde-theta}
\qt_\theta(y) =
\int w(y,x,\theta)\,\nu(x)\,q(x,y)\,\dd x \; ,
\end{align}
where the particle-level weight $\nu(x)$ corrects $q(x)$ and $w(y,x,\theta)$ corrects $q(y|x)$. This formulation allows us to only require that there exists an optimal $\theta_\text{data}$ for which
\begin{align}
q(y|x,\theta_\text{data})
% = w(y,x,\theta_\text{data}) \, q(y|x)
=p(y|x) \; .
\label{eq:profile_opt}
\end{align}

The response correction $w(y,x,\theta)$ is generally not known. To estimate it we train a classifier with 
\begin{align}
    \label{eq:w-func-loss}
       \mathcal{L}_\text{BCE}[w] = -\mathbb{E}_{q(y|x,\theta)q(x)q(\theta)} &\left[\log\frac{w(y,x,\theta)}{1+w(y,x,\theta)}\right]  \\
        -\mathbb{E}_{q(y|x)q(x)q(\theta)} &\left[\log\frac{1}{1+w(y,x,\theta)}\right] \;. \notag
\end{align}
We show in App.~\ref{app:proofs} that $\mathcal{L}_\text{BCE}[w]$ is indeed minimized by the response-kernel ratio $w(y,x,\theta)$. The first expectation is over joint simulated samples of $(\theta,x,y)$. For the second expectation, $\theta$ is sampled independently of the $(x,y)$ pair, in practice by selecting $\theta$ at random from other events in the dataset. Because both classes are built from the same particle-level events and nuisance labels, the particle-level density and $q(\theta)$ cancel, and a single classifier suffices.

We briefly highlight the utility of the distribution $q(\theta)$, rather than fixing a nominal~$\bar\theta$~\cite{Chan:2023tbf,Zhu:2025uyn,Zhu:2024drd}. Restricting the Simulation to a single choice, $q(\theta)=\delta(\theta-\bar\theta)$, can be problematic when $\left|\theta-\bar\theta\right|$ is large. In that case $w(y,x,\theta)$ may become undefined where support from $q(y|x,\bar\theta)$ is lacking. Even finite large corrections threaten the accurate estimation of $w(y,x,\theta)$ and reduce the effective statistics in the unfolding step. For this reason, we advocate for a uniform $q(\theta)$ over a range where the $\theta$ fit will be valid, as done in the CMS experiment. This guarantees that $w(y,x,\theta)$ is defined and reduces the size of the correction.

\subsection{Profile \textsc{OmniFold}}
\label{sec:profile-omnifold}

Profile \textsc{OmniFold}~\cite{Zhu:2025uyn,Zhu:2024drd} extends the algorithm described in Sec.~\ref{sec:omnifold} to the $\theta$-dependent response $q(y|x)\,w(y,x,\theta)$, maximizing the likelihood of Eq.~\eqref{eq:of-loglik} with this response and an optional prior $p_0(\theta)$. It alternates the two classifier reweightings, now with the response correction at the current value $\theta^{(k)}$, and adds an update of the nuisance parameter:
\begin{enumerate}
\item Detector-level ratio
\begin{align}
 r^{(k)}(y)&= \frac{p(y)}{\qt^{(k)}(y)} \\
 \quad \text{with} \quad
 \qt^{(k)}(y)&=\int w(y,x,\theta^{(k)})\,\nu^{(k)}(x)\,q(x,y)\,\dd x \notag 
\end{align}

\item Particle-level update
\begin{align}
\nu^{(k+1)}(x) &= \nu^{(k)}(x)\, \frac{\qt^{(k)}(x)}{q(x)} \\
\quad \text{with} \quad
\qt^{(k)}(x) &=\int w(y,x,\theta^{(k)})\,r^{(k)}(y)\,q(x,y)\,\dd y \notag 
\end{align}

\item Nuisance update ($M$-step)
\begin{align}
\label{eq:pof-mstep}
\theta^{(k+1)} = \arg\max_\theta \bigg[ &\int q(x,y)\, \nu^{(k)}(x) w(y,x,\theta^{(k)}) \notag \\
&\times \, r^{(k)}(y)\, \log w(y,x,\theta)~\dd x\, \dd y\  \\
&+ \log p_0(\theta)\ \bigg] \notag 
\end{align}
\end{enumerate}
The weights $\nu^{(k)}\,w\,r^{(k)}$ carry the paired Simulation to the Data at detector level and to the current posterior over $x$ at particle level. We evaluate the integral of Eq.~\eqref{eq:pof-mstep} as a sum over the Simulation and maximize it over a grid of values,
\begin{align}
\theta^{(k+1)} = \arg\max_{\theta\in\text{grid}}
\sum_{(x_i,y_i)\in\text{sim}} &\nu^{(k)}(x_i)\, w(y_i,x_i,\theta^{(k)})\, r^{(k)}(y_i) \notag \\
&\times \log w(y_i,x_i,\theta) \; ,
\label{eq:gridsearch}
\end{align}
without a prior term, as we use no auxiliary measurements. Because the likelihood is not concave once $\nu$ and $\theta$ are both free, the iteration can stall far from $\theta_\text{data}$ when started far from it~\cite{Zhu:2025uyn}. As proposed there, we run Profile \textsc{OmniFold} from several initial values $\theta^{(0)}$ and keep the solution with the highest goodness of fit of the final detector-level classifier.

\subsection{Profiling with Gradient Descent}
\label{sec:profile-gradient}

Profile \textsc{OmniFold} alternates between updating the particle-level weights $\nu$ and the nuisance parameter $\theta$. Each $\theta$ update, the $M$-step, is a separate maximization over a grid of values. The non-iterative nature of the methods we develop below means that these steps can be replaced by a single optimization. In particular, any unfolding method that fits the reweighted Simulation to the Data by minimizing a detector-level loss $\mathcal{D}$ can include the response correction through the effective weights of Eq.~\eqref{eq:effweight} and treat $\theta$ as an additional trainable parameter,
\begin{align}
\label{eq:profile-joint}
\min_{\nu,\,\theta}\;\Big[\,\mathcal{D}\big(\qt_\theta,p\big) - \log p_0(\theta)\,\Big] \notag \\
\text{with}\quad \int\nu(x)\,q(x)\,\dd x = 1 \; .
\end{align}
If $\mathcal{D}$ vanishes only for $\qt_\theta=p$, then the minimum is reached at
$\theta=\theta_\text{data}$ and $\nu(x)=p(x)/q(x)$ by Eq.~\eqref{eq:profile_opt}.

In our formulation, $\theta$ enters $\qt_\theta$ only through 
effective weights $\nu(x)\,w(y,x,\theta)$. The gradient of the loss with respect to $\theta$ is given by the chain rule,
\begin{align}
\label{eq:profile-grad}
\frac{\partial\mathcal{D}}{\partial\theta} &= \int \; \frac{\delta\mathcal{D}}{\delta\qt_\theta(y)}\;
   \frac{\partial\qt_\theta(y)}{\partial\theta}\ \dd y \notag\\
&= \mathbb{E}_{q(x,y)}\left[ \frac{\delta\mathcal{D}}{\delta\qt_\theta(y)}\;
   \nu(x)\,\frac{\partial w(y,x,\theta)}{\partial\theta}\right]\; .
\end{align}
The functional derivative $\delta\mathcal{D}/\delta\qt_\theta(y)$ already enters the gradient for $\nu$ in RAN and AUSSIE. The only additional requirement compared to non-profiled unfolding is for $w(y,x,\theta)$ to be differentiable in $\theta$. This holds for the closed form of the Gaussian example as well as for the classifier of Eq.~\eqref{eq:w-func-loss}. The nuisance parameter can therefore be updated by the same stochastic gradient optimization as the networks, without an EM loop and without a grid.

For high-dimensional $\theta$, joint gradient descent avoids the curse of dimensionality that accompanies grid-based profiling. A grid with $n$ values per nuisance parameter has $n^{d}$ points for $d$ parameters. At each grid point, $w$ is  evaluated on the entire Simulation, so its cost grows exponentially with $d$. The gradient only costs one backward pass through $w$ for all components of $\theta$ together. This also has the advantage that $\widehat\theta$ is not limited  to the grid points or limited by the finite grid resolution.

We will see that Profile RAN and Profile AUSSIE are two complementary realizations of Eq.~\eqref{eq:profile-joint} and differ only in the formulations of $\mathcal{D}$ and how $\theta$ is updated during training. In particular, for Profile RAN, $\mathcal{D}$ is the Wasserstein distance, estimated by the critic. For Profile AUSSIE, $\mathcal{D}$ is the kernel norm of a consistency condition with a fixed pretrained classifier.

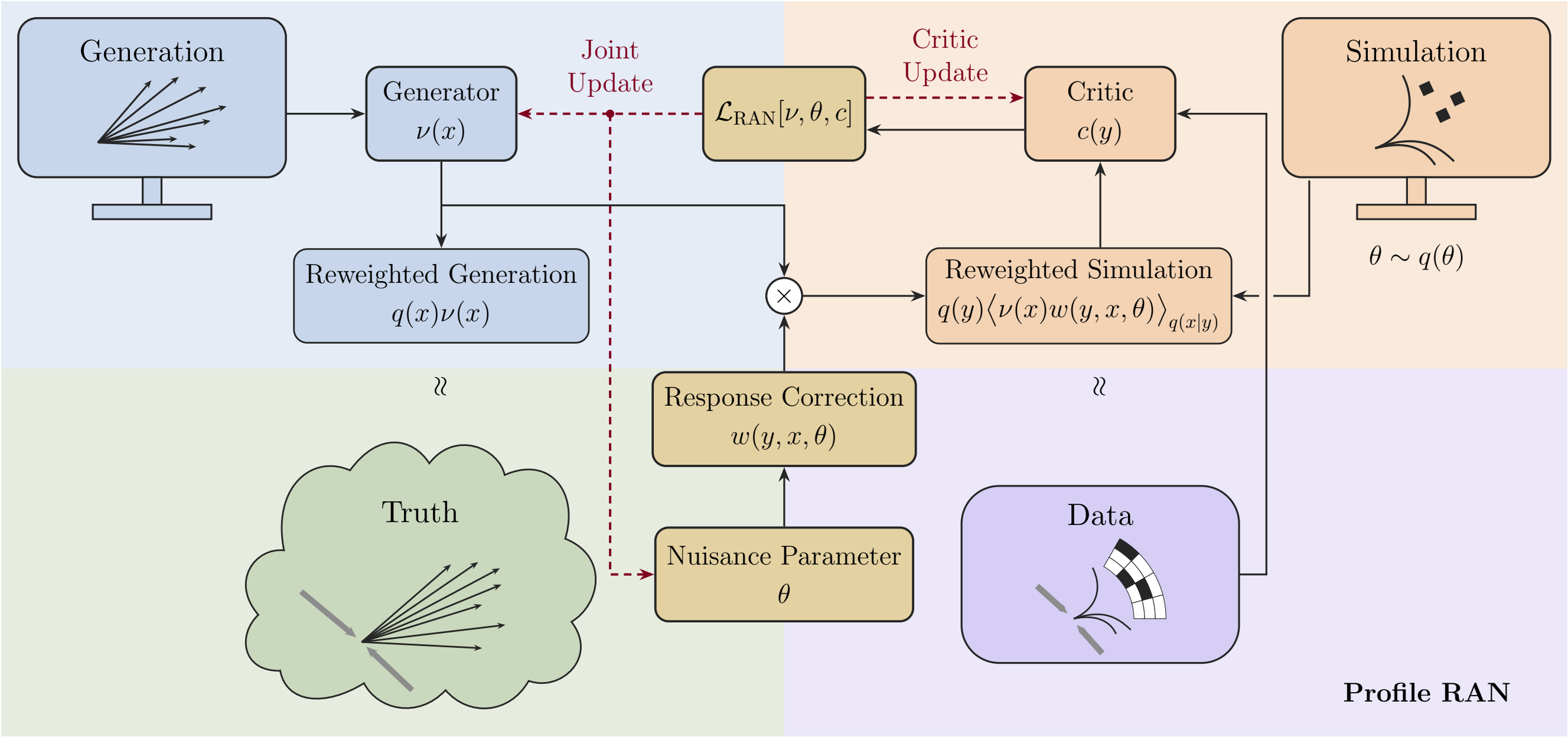
\begin{figure*}[t]
\centering
\scalebox{0.6}{\renewcommand{\FS}{\fontsize{14.5}{17.5}\selectfont}
\begin{tikzpicture}[
 font=\rmfamily\FS,>=Stealth,
 flow/.style={-{Stealth[length=5.2pt,width=4pt,scale=1.5]},line width=1.0pt,draw=ink},
 net/.style={draw=ink,rounded corners=7pt,line width=1.2pt,minimum width=2.8cm,minimum height=1.749cm,
   align=center,inner sep=6pt,font=\rmfamily\FS},
 reweighted/.style={draw=ink,rounded corners=7pt,line width=0.9pt,minimum width=4.432cm,minimum height=1.749cm,
   align=center,inner sep=6pt,font=\rmfamily\FS},
 note/.style={font=\rmfamily\FS,align=center},
 update/.style={font=\rmfamily\FS,text=omburgundy,align=center},
 dashedupdate/.style={flow,draw=omburgundy,line width=1.25pt,dashed,dash pattern=on 4pt off 3pt}
]
\newcommand{\OMmonitor}[4]{%
  \begin{scope}[shift={#1},scale=1.35,transform shape]
    \path[draw=ink,line width=1.1pt,fill=#2,rounded corners=10pt]
      (-1.85,-1.10) rectangle (1.85,1.10);
    \path[draw=ink,line width=1.0pt,fill=#2]
      (-0.13,-1.10) rectangle (0.13,-1.48);
    \path[draw=ink,line width=1.0pt,fill=#2]
      (-0.82,-1.48) rectangle (0.82,-1.68);
    \node[font=\rmfamily\FSMON] at (0,0.65) {#3};
    #4
  \end{scope}}

% ---- the two simulated samples ----
\OMmonitor{(2.2,4.9)}{boxgen}{Generation}{%
 \begin{scope}[shift={(-0.75,-0.62)}]
  \foreach \x/\y in {1.10/0.05,1.36/-0.06,1.56/0.30,1.78/0.50,1.50/0.77,1.12/0.91,0.74/0.86}{
   \draw[-{Stealth[length=4.3pt,width=3.5pt]},draw=ink,line width=1.0pt]
     (0,0) -- (\x,\y);
  }
 \end{scope}}
\OMmonitor{(25.8,4.9)}{boxsim}{Simulation}{%
 \begin{scope}[shift={(-0.57,-0.70)},draw=ink,line width=1.1pt]
  \draw (0,0) .. controls (0.48,0.17) and (0.58,0.63) .. (0.38,1.01);
  \draw (0,0) .. controls (0.55,0.20) and (0.84,0.07) .. (1.09,-0.18);
  \draw (0,0) .. controls (0.43,0.11) and (0.67,0.01) .. (0.83,-0.23);
  \foreach \x/\y in {1.10/0.58,0.67/0.72,0.90/0.35}{
   \path[fill=ink,draw=none,rotate around={25:(\x,\y)}]
     (\x,\y) rectangle ++(0.16,0.16);
  }
 \end{scope}}

% ---- Data (detector level, Nature) ----
\begin{scope}[shift={(19.9,-4)},scale=1.4,transform shape]
 \path[draw=ink,fill=boxdata,line width=1pt,rounded corners=20pt]
   (-1.85,-1.18) rectangle (1.85,1.18);
 \node[font=\rmfamily\FSDATA] at (0,0.80) {Data};
 \begin{scope}[shift={(-0.355,-0.59)},scale=0.68]
  \draw[ink,line width=0.85pt] (0,0) .. controls (0.50,0.22) and (0.55,0.64) .. (0.37,1.00);
  \draw[ink,line width=0.85pt] (0,0) .. controls (0.55,0.18) and (0.83,0.06) .. (1.12,-0.22);
  \draw[ink,line width=0.85pt] (0,0) .. controls (0.42,0.09) and (0.72,-0.04) .. (0.83,-0.30);
  \draw[-{Stealth[length=5pt,width=4pt]},black!45,line width=3.2pt]
   (-0.72,0.64) -- (-0.12,0.10);
  \draw[-{Stealth[length=5pt,width=4pt]},black!45,line width=3.2pt]
   (0.56,-0.68) -- (0.06,-0.12);
  \foreach \r in {1.18,1.39,1.60}{
   \foreach \ang in {0,15,30,45}{
    \pgfmathsetmacro{\outerr}{\r+0.21}
    \pgfmathsetmacro{\outera}{\ang+15}
    \path[draw=ink,line width=0.35pt,fill=white]
      (\ang:\r) arc[start angle=\ang,end angle=\outera,radius=\r]
      -- (\outera:\outerr) arc[start angle=\outera,end angle=\ang,radius=\outerr] -- cycle;
   }
  }
  \foreach \r/\ang in {1.18/30,1.39/15,1.60/45}{
   \pgfmathsetmacro{\outerr}{\r+0.21}
   \pgfmathsetmacro{\outera}{\ang+15}
   \path[fill=ink,draw=ink,line width=0.25pt]
    (\ang:\r) arc[start angle=\ang,end angle=\outera,radius=\r]
    -- (\outera:\outerr) arc[start angle=\outera,end angle=\ang,radius=\outerr] -- cycle;
  }
 \end{scope}
\end{scope}

% ---- Truth (particle level, Nature): closure reference only ----
\begin{scope}[shift={(7.2,-4)},scale=1.45,transform shape]
\begin{scope}[shift={(-9.0,-5.89)}]
\path[draw=ink,line width=0.9pt,fill=boxtruth]
 (7.20,4.65) .. controls (6.70,4.64) and (6.65,5.12) .. (6.92,5.37)
 .. controls (6.55,5.80) and (6.88,6.24) .. (7.25,6.20)
 .. controls (7.09,7.00) and (7.60,7.45) .. (8.10,7.23)
 .. controls (8.47,7.74) and (8.91,7.65) .. (9.12,7.32)
 .. controls (9.46,7.76) and (10.02,7.51) .. (10.09,7.17)
 .. controls (10.68,7.43) and (11.05,6.94) .. (10.87,6.35)
 .. controls (11.44,6.12) and (11.32,5.50) .. (10.95,5.28)
 .. controls (11.30,4.83) and (10.82,4.37) .. (10.40,4.52)
 .. controls (10.15,4.08) and (9.62,4.06) .. (9.33,4.40)
 .. controls (8.97,4.02) and (8.45,4.15) .. (8.28,4.49)
 .. controls (7.78,4.18) and (7.28,4.23) .. cycle;
\node[font=\rmfamily\FSTRUTH] at (9.0,6.70) {Truth};
\begin{scope}[shift={(8.25,5.02)}]
 \draw[-{Stealth[length=6pt,width=5pt]},black!45,line width=3pt] (-0.78,0.65)--(-0.07,0.06);
 \draw[-{Stealth[length=6pt,width=5pt]},black!45,line width=3pt] (0.65,-0.62)--(0.06,-0.06);
 \foreach \x/\y in {1.15/1.0,1.50/1.03,1.78/0.95,1.80/0.74,1.55/0.48,1.85/0.22,1.55/-0.08}{
  \draw[-{Stealth[length=4.3pt,width=3.3pt]},ink,line width=0.9pt] (0,0)--(\x,\y);
 }
\end{scope}
\end{scope}
\end{scope}

% ---- method name ----
\node at (26, -6.2) {\Large\textbf{Profile RAN}};

% ---- reweighted samples, induced-weight junction, nuisance parameter ----
\node[reweighted,fill=boxgen] (rgen) at (7.6,1.2) {Reweighted Generation\\[3pt]$q(x)\nu(x)$};
\node[reweighted,fill=boxsim] (rsim) at (19.5,1.2) {Reweighted Simulation\\[3pt]$ q(y)\big\langle \nu(x)w(y,x,\theta)\big\rangle_{q(x|y)}$};
\node[circle,draw=ink,fill=white,line width=1.1pt,inner sep=1.5pt] (times) at (14,1.2) {$\times$};
\node[net,fill=filltheta] (wfunc) at (14,-1.1) {Response Correction\\[3pt]$w(y,x,\theta)$};
\node[net,fill=filltheta] (theta) at (14,-4) {Nuisance Parameter\\[3pt] $\theta$};
\draw[flow] ([yshift=0.8cm]rgen.north) -| (times.north);
\draw[flow] (times.east) -- (rsim.west);
\draw[flow] (theta.north) -- (wfunc.south);
\draw[flow] (wfunc.north) -- (times.south);
\node[rotate=90] at (7.6,-0.4816) {$\approx$};
\node[rotate=90] at (19.9,-0.4816) {$\approx$};

% ---- generator, loss, critic ----
\node[net,fill=boxgen] (gen) at (7.6,4.6) {Generator\\[3pt]$\nu(x)$};
\node[net,fill=filltheta] (loss) at (14,4.6) {$\mathcal{L}_\text{RAN}[\nu,\theta,c]$};
\node[net,fill=boxsim] (crit) at (19.9,4.6) {Critic\\[3pt]$c(y)$};
\draw[flow] (4.698,4.6) -- (gen.west);
\draw[flow] (gen.south) -- (rgen.north);
\draw[flow] (19.9,0 |- rsim.north) -- (crit.south);
\draw[flow] ([yshift=-0.3cm]crit.west) -- ([yshift=-0.3cm]loss.east);
% Simulation -> Reweighted Simulation (the critic sees only the reweighted events)
\draw[flow] (23.8,3.355) |- (rsim.east);
\node[note,anchor=west] at (24.8,1.916) {$\theta\sim q(\theta)$};

% Data -> critic, crossing the Simulation feed once
\gap{panelsim}{23.0}{1.2}
\draw[flow] (22.49,-4) -- (23.0,-4) -- (23.0,4.6) -- (crit.east);

% adversarial update of the critic from the loss (maximization)
\draw[dashedupdate] ([yshift=0.3cm]loss.east) -- ([yshift=0.3cm]crit.west);
\node[update,anchor=south] at ([yshift=0.4cm]$(loss.east)!0.5!(crit.west)$) {Critic\\Update};

% joint update of the generator and theta from the loss (minimization)
\draw[dashedupdate] (loss.west) -- (gen.east);
\coordinate (updatenode) at (10.75,4.6);
\draw[dashedupdate] (updatenode) |- (theta.west);
\fill[omburgundy] (updatenode) circle (2.2pt);
\node[update,anchor=south] at ([yshift=0.2cm]updatenode) {Joint\\Update};   % along the branch
% ---- background panels (Monte Carlo / Nature x particle / detector) ----
% The Monte Carlo / Nature seam is at half height and the other seam on the centre column,
% so that the four colours cover equal areas.
\coordinate (bbsw) at (current bounding box.south west);
\coordinate (bbne) at (current bounding box.north east);
\begin{scope}[on background layer]
 \fill[panelgen] let \p1=(bbsw),\p2=(bbne) in ({\x1-0.3cm},{0.5*\y1+0.5*\y2}) rectangle (14cm,{\y2+0.3cm});
 \fill[panelsim] let \p1=(bbsw),\p2=(bbne) in (14cm,{0.5*\y1+0.5*\y2}) rectangle ({\x2+0.3cm},{\y2+0.3cm});
 \fill[paneltruth] let \p1=(bbsw),\p2=(bbne) in ({\x1-0.3cm},{\y1-0.3cm}) rectangle (14cm,{0.5*\y1+0.5*\y2});
 \fill[paneldata] let \p1=(bbsw),\p2=(bbne) in (14cm,{\y1-0.3cm}) rectangle ({\x2+0.3cm},{0.5*\y1+0.5*\y2});
 \path let \p1=(bbsw),\p2=(bbne) in \pgfextra{\pgfmathparse{0.5*\y1+0.5*\y2}\typeout{SEAMY \pgfmathresult}%
   \pgfmathparse{0.5*\x1+0.5*\x2}\typeout{SEAMX \pgfmathresult}};
\end{scope}
\end{tikzpicture}}
\caption{Schematic of Profile RAN. The critic $c(y)$ is trained to maximize the Wasserstein distance between the Data and the Reweighted Simulation while the generator and the nuisance parameter $\theta$ are trained to minimize it (joint update). After a search phase, $\theta$ is fixed at its average and the training continues at fixed $\theta$ (Sec.~\ref{sec:profileran}). At convergence, the reweighted Generation approximates the Truth and $\theta$ approximates the true nuisance value.}
\label{fig:overview}
\end{figure*}

\subsection{Profile RAN}
\label{sec:profileran}

Profile RAN retains the RAN structure, requires no EM loop, assesses detector-level agreement through optimal transport rather than classification, and requires overlapping support only at the particle level.

Given an explicitly known or learned response correction, Profile RAN seeks the generator parameters $\beta$ and the nuisance parameters $\theta$ such that $\qt_\theta(y)$ matches $p(y)$. Optionally, it includes a prior $p_0(\theta)$, representing an auxiliary measurement. Substituting Eq.~\eqref{eq:qtilde-theta} into the KR dual Eq.~\eqref{eq:kr-dual} yields the objective
\begin{align}
\label{eq:pran-objective}
\min_{\beta,\,\theta}
\max_{\lVert c \rVert_{\text{Lip}} \le 1}
\mathcal{L}[\nu,\theta,c]
=
\frac{\displaystyle\sum_{(x_i,y_i)\in\text{sim}}
\nu(x_i)\,w(y_i,x_i,\theta)\,c(y_i)}
     {\displaystyle\sum_{x_i\in\text{sim}}
\nu(x_i)\,w(y_i,x_i,\theta)} \notag \\
- \frac{1}{N_{\text{data}}}\sum_{y_j\in\text{data}} c(y_j)
- \log p_0(\theta).
\end{align}
The optimization decouples analogously to Profile \textsc{OmniFold}: for fixed $\theta$, the min-max over $(\beta,c)$ is precisely a RAN minimization with $\nu(x)w(y,x,\theta)$ substituted for $\nu(x)$. At the population level, the objective
\begin{align}
\label{eq:pran-population}
\min_{\nu,\theta}\;
\Big[\,W_1\big(\qt_\theta,p\big) - \log p_0(\theta)\,\Big] \notag \\
\text{with}\quad
\int \nu(x)\,q(x)\, \dd x = 1
\end{align}
reaches its minimum $W_1=0$ at $\theta=\theta_\text{data}$ and $\nu(x)=p(x)/q(x)$, where $\qt_\theta(y)=p(y)$ by Eq.~\eqref{eq:profile_opt}. If the response family is identifiable from the detector-level Data, no other value of $\theta$ reaches this optimum, as shown in App.~\ref{app:proofs}. Profile RAN corresponds to Eq.~\eqref{eq:profile-joint} with $\mathcal{D}=W_1$, and $\theta$ is trained by gradient descent on Eq.~\eqref{eq:pran-objective}, much like the generator. With $\langle\cdot\rangle_\theta$ the average over the Simulation with the effective weights $\nu(x)\,w(y,x,\theta)$, Eq.~\eqref{eq:profile-grad} becomes
\begin{align}
\label{eq:pran-theta-grad}
\frac{\partial\mathcal{L}}{\partial\theta}
= \Big\langle \big(c(y)-\langle c\rangle_\theta\big)\,
\frac{\partial\log w(y,x,\theta)}{\partial\theta} \Big\rangle_\theta
- \frac{\partial \log p_0(\theta)}{\partial \theta} \; ,
\end{align}
including a covariance term between the critic and the score of the response correction. Gradient descent then moves $\theta$ so as to lower (raise) the effective weights where the critic indicates an excess (deficit) of the reweighted Simulation over the Data.

As illustrated in Fig.~\ref{fig:overview}, we implement the standard RAN generator-critic game, applied to the effective weights, with $\theta$ as an additional trainable parameter. Every minibatch update of the critic uses the effective weights at the current value of $\theta$, with Data events assigned unit weight. Every generator update also takes a gradient step in $\theta$, with its own optimizer, through a differentiable $w(y,x,\theta)$. The generator output is clipped before the response correction is applied. The effective weight is not clipped, so the response correction reaches the critic undistorted. The effective weights are normalized by their minibatch mean, and the gradient flows through this normalization, so that the adversarial term is blind to the overall weight scale, which is set by the weight penalty of Eq.~\eqref{eq:wpen} on $\nu(x)w(y,x,\theta)$. In the penalty, $w$ enters as a fixed multiplier, so that the penalty does not pull on $\theta$. For fixed $\theta$ this solves exactly the RAN problem with $\nu(x)w(y,x,\theta)$ in place of $\nu$.

The updates also leave oscillations in $\nu(x)$, which bias the unfolded spectrum. We suppress them with a Tikhonov-type curvature penalty~\cite{Phillips_1962,Tikhonov:1963,Twomey_1963} on the generator output,
\begin{align}
\label{eq:curv}
  \mathcal{L}_\text{curv}
  &= \lambda_c \,\big\langle D_h(x)^2 \big\rangle \\
  D_h(x) &= \frac{\log \nu(x+h)+\log \nu(x-h)-2\log \nu(x)}{h^2} \; , \notag 
\end{align}
with the average over the simulated events of the minibatch and a fixed step $h$ in units of the standard deviation of the particle-level input. This is a type of regularization frequently used in binned unfolding~\cite{Blobel:1984ku,Hocker:1995kb,Schmitt:2012kp}. As in Ref.~\cite{Hocker:1995kb}, it acts on the ratio of the unfolded to the simulated spectrum and significantly improves performance for both Profile AUSSIE and Profile RAN.

Finally, the generator does not settle at a fixed point, so its weights fluctuate between checkpoints. We therefore also score exponential moving averages of its parameters~\cite{Polyak_1992,Karras:2017bia,Yazici:2018} with half-lives of $500$, $2000$ and $8000$ generator updates, and the average of the normalized weights of the last five scored checkpoints~\cite{Huang:2017snapshot}. All candidates are scored with the same detector-level criterion (Sec.~\ref{sec:gauss}), and the best one is kept. The moving averages restart from the current generator when $\theta$ is fixed, see below.

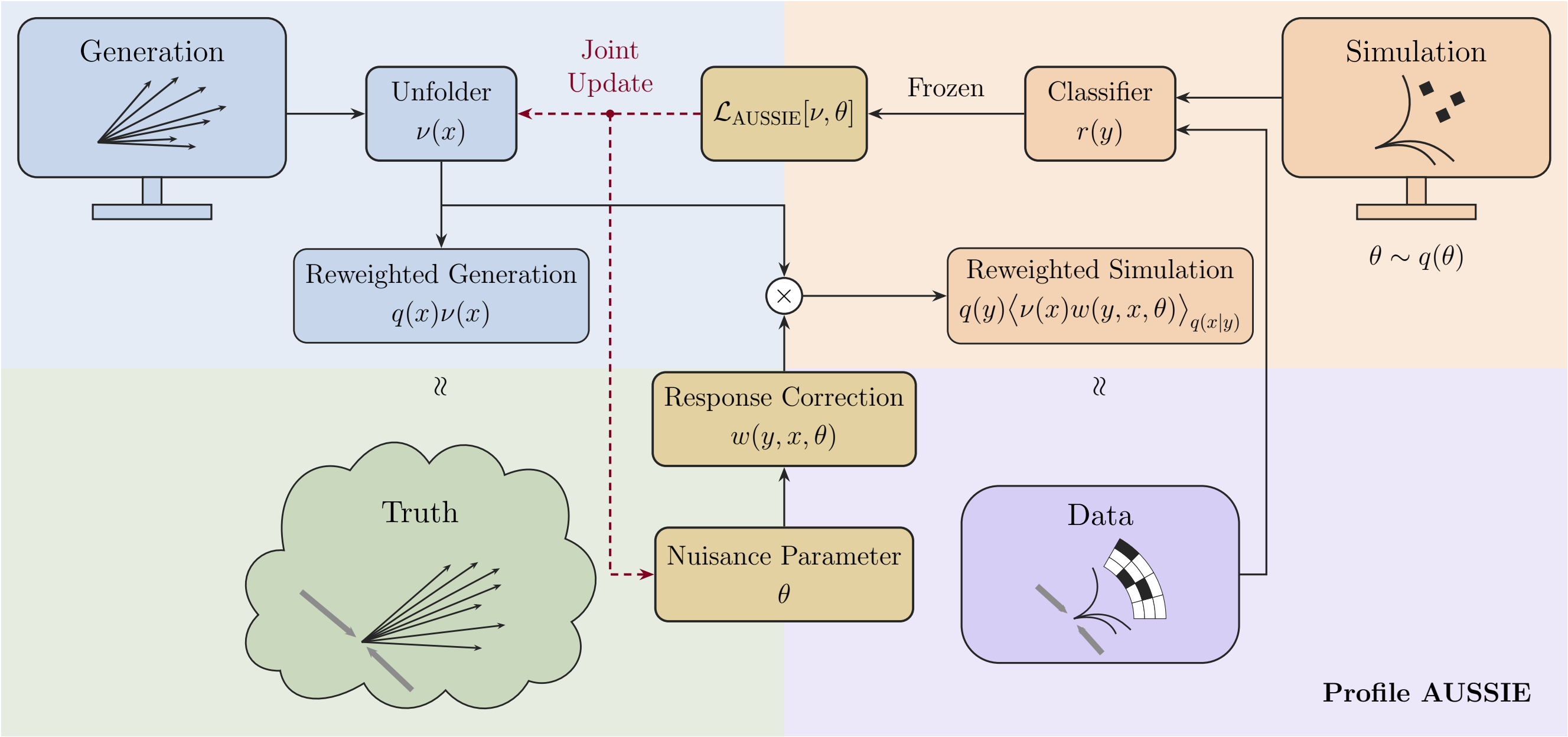
\begin{figure*}[t]
\centering
\scalebox{0.6}{\renewcommand{\FS}{\fontsize{14.5}{17.5}\selectfont}
\begin{tikzpicture}[
 font=\rmfamily\FS,>=Stealth,
 flow/.style={-{Stealth[length=5.2pt,width=4pt,scale=1.5]},line width=1.0pt,draw=ink},
 net/.style={draw=ink,rounded corners=7pt,line width=1.2pt,minimum width=2.8cm,minimum height=1.749cm,
   align=center,inner sep=6pt,font=\rmfamily\FS},
 reweighted/.style={draw=ink,rounded corners=7pt,line width=0.9pt,minimum width=4.432cm,minimum height=1.749cm,
   align=center,inner sep=6pt,font=\rmfamily\FS},
 note/.style={font=\rmfamily\FS,align=center},
 update/.style={font=\rmfamily\FS,text=omburgundy,align=center},
 dashedupdate/.style={flow,draw=omburgundy,line width=1.25pt,dashed,dash pattern=on 4pt off 3pt}
]
\newcommand{\OMmonitor}[4]{%
  \begin{scope}[shift={#1},scale=1.35,transform shape]
    \path[draw=ink,line width=1.1pt,fill=#2,rounded corners=10pt]
      (-1.85,-1.10) rectangle (1.85,1.10);
    \path[draw=ink,line width=1.0pt,fill=#2]
      (-0.13,-1.10) rectangle (0.13,-1.48);
    \path[draw=ink,line width=1.0pt,fill=#2]
      (-0.82,-1.48) rectangle (0.82,-1.68);
    \node[font=\rmfamily\FSMON] at (0,0.65) {#3};
    #4
  \end{scope}}

% ---- the two simulated samples ----
\OMmonitor{(2.2,4.9)}{boxgen}{Generation}{%
 \begin{scope}[shift={(-0.75,-0.62)}]
  \foreach \x/\y in {1.10/0.05,1.36/-0.06,1.56/0.30,1.78/0.50,1.50/0.77,1.12/0.91,0.74/0.86}{
   \draw[-{Stealth[length=4.3pt,width=3.5pt]},draw=ink,line width=1.0pt]
     (0,0) -- (\x,\y);
  }
 \end{scope}}
\OMmonitor{(25.8,4.9)}{boxsim}{Simulation}{%
 \begin{scope}[shift={(-0.57,-0.70)},draw=ink,line width=1.1pt]
  \draw (0,0) .. controls (0.48,0.17) and (0.58,0.63) .. (0.38,1.01);
  \draw (0,0) .. controls (0.55,0.20) and (0.84,0.07) .. (1.09,-0.18);
  \draw (0,0) .. controls (0.43,0.11) and (0.67,0.01) .. (0.83,-0.23);
  \foreach \x/\y in {1.10/0.58,0.67/0.72,0.90/0.35}{
   \path[fill=ink,draw=none,rotate around={25:(\x,\y)}]
     (\x,\y) rectangle ++(0.16,0.16);
  }
 \end{scope}}

% ---- Data (detector level, Nature) ----
\begin{scope}[shift={(19.9,-4)},scale=1.4,transform shape]
 \path[draw=ink,fill=boxdata,line width=1pt,rounded corners=20pt]
   (-1.85,-1.18) rectangle (1.85,1.18);
 \node[font=\rmfamily\FSDATA] at (0,0.80) {Data};
 \begin{scope}[shift={(-0.355,-0.59)},scale=0.68]
  \draw[ink,line width=0.85pt] (0,0) .. controls (0.50,0.22) and (0.55,0.64) .. (0.37,1.00);
  \draw[ink,line width=0.85pt] (0,0) .. controls (0.55,0.18) and (0.83,0.06) .. (1.12,-0.22);
  \draw[ink,line width=0.85pt] (0,0) .. controls (0.42,0.09) and (0.72,-0.04) .. (0.83,-0.30);
  \draw[-{Stealth[length=5pt,width=4pt]},black!45,line width=3.2pt]
   (-0.72,0.64) -- (-0.12,0.10);
  \draw[-{Stealth[length=5pt,width=4pt]},black!45,line width=3.2pt]
   (0.56,-0.68) -- (0.06,-0.12);
  \foreach \r in {1.18,1.39,1.60}{
   \foreach \ang in {0,15,30,45}{
    \pgfmathsetmacro{\outerr}{\r+0.21}
    \pgfmathsetmacro{\outera}{\ang+15}
    \path[draw=ink,line width=0.35pt,fill=white]
      (\ang:\r) arc[start angle=\ang,end angle=\outera,radius=\r]
      -- (\outera:\outerr) arc[start angle=\outera,end angle=\ang,radius=\outerr] -- cycle;
   }
  }
  \foreach \r/\ang in {1.18/30,1.39/15,1.60/45}{
   \pgfmathsetmacro{\outerr}{\r+0.21}
   \pgfmathsetmacro{\outera}{\ang+15}
   \path[fill=ink,draw=ink,line width=0.25pt]
    (\ang:\r) arc[start angle=\ang,end angle=\outera,radius=\r]
    -- (\outera:\outerr) arc[start angle=\outera,end angle=\ang,radius=\outerr] -- cycle;
  }
 \end{scope}
\end{scope}

% ---- Truth (particle level, Nature): closure reference only ----
\begin{scope}[shift={(7.2,-4)},scale=1.45,transform shape]
\begin{scope}[shift={(-9.0,-5.89)}]
\path[draw=ink,line width=0.9pt,fill=boxtruth]
 (7.20,4.65) .. controls (6.70,4.64) and (6.65,5.12) .. (6.92,5.37)
 .. controls (6.55,5.80) and (6.88,6.24) .. (7.25,6.20)
 .. controls (7.09,7.00) and (7.60,7.45) .. (8.10,7.23)
 .. controls (8.47,7.74) and (8.91,7.65) .. (9.12,7.32)
 .. controls (9.46,7.76) and (10.02,7.51) .. (10.09,7.17)
 .. controls (10.68,7.43) and (11.05,6.94) .. (10.87,6.35)
 .. controls (11.44,6.12) and (11.32,5.50) .. (10.95,5.28)
 .. controls (11.30,4.83) and (10.82,4.37) .. (10.40,4.52)
 .. controls (10.15,4.08) and (9.62,4.06) .. (9.33,4.40)
 .. controls (8.97,4.02) and (8.45,4.15) .. (8.28,4.49)
 .. controls (7.78,4.18) and (7.28,4.23) .. cycle;
\node[font=\rmfamily\FSTRUTH] at (9.0,6.70) {Truth};
\begin{scope}[shift={(8.25,5.02)}]
 \draw[-{Stealth[length=6pt,width=5pt]},black!45,line width=3pt] (-0.78,0.65)--(-0.07,0.06);
 \draw[-{Stealth[length=6pt,width=5pt]},black!45,line width=3pt] (0.65,-0.62)--(0.06,-0.06);
 \foreach \x/\y in {1.15/1.0,1.50/1.03,1.78/0.95,1.80/0.74,1.55/0.48,1.85/0.22,1.55/-0.08}{
  \draw[-{Stealth[length=4.3pt,width=3.3pt]},ink,line width=0.9pt] (0,0)--(\x,\y);
 }
\end{scope}
\end{scope}
\end{scope}

% ---- method name ----
\node at (26, -6.2) {\Large\textbf{Profile AUSSIE}};
% \node[note,anchor=south] at (14,1.65) {Induced Weights\\[1pt]$\nu(x)\,w(y,x,\theta)$};

% ---- reweighted samples, induced-weight junction, nuisance parameter ----
\node[reweighted,fill=boxgen] (rgen) at (7.6,1.2) {Reweighted Generation\\[3pt]$q(x)\nu(x)$};
\node[reweighted,fill=boxsim] (rsim) at (19.9,1.2) {Reweighted Simulation\\[3pt]$ q(y)\big\langle \nu(x)w(y,x,\theta)\big\rangle_{q(x|y)}$};
\node[circle,draw=ink,fill=white,line width=1.1pt,inner sep=1.5pt] (times) at (14,1.2) {$\times$};
\node[net,fill=filltheta] (wfunc) at (14,-1.1) {Response Correction\\[3pt]$w(y,x,\theta)$};
\node[net,fill=filltheta] (theta) at (14,-4) {Nuisance Parameter\\[3pt] $\theta$};
% \draw[line width=1.0pt,draw=ink] (rgen.east) -- (times.west);
\draw[flow] ([yshift=0.8cm]rgen.north) -| (times.north);
\draw[flow] (times.east) -- (rsim.west);
\draw[flow] (theta.north) -- (wfunc.south);
\draw[flow] (wfunc.north) -- (times.south);
\node[rotate=90] at (7.6,-0.4816) {$\approx$};
\node[rotate=90] at (19.9,-0.4816) {$\approx$};

\node[net,fill=boxgen] (nu) at (7.6,4.6) {Unfolder\\[3pt]$\nu(x)$};
\node[net,fill=filltheta] (loss) at (14,4.6) {$\mathcal{L}_\text{AUSSIE}
% $\\[3pt]$
[\nu,\theta]$};
\node[net,fill=boxsim] (cls) at (19.9,4.6) {Classifier\\[3pt]$r(y)$};
% \node[note,anchor=north east]{pretrained,\\fixed};
%  at (19.75,3.625)
\draw[flow] (4.698,4.6) -- (nu.west);
\draw[flow] (nu.south) -- (rgen.north);
% \draw[flow] (rsim.north) -- (cls.south);
\draw[flow] (cls.west) -- (loss.east) node[midway, above, yshift=0.2cm] {Frozen};
\draw[flow] (23.3,4.9) -- (21.3,4.9);
% \draw[flow] (24.2,3.355) -- (24.2,1.2) -- (rsim.east);
\node[note,anchor=west] at (24.8,1.916) {$\theta\sim q(\theta)$};
% \node[note,anchor=south] at (14,1.65) {Induced Weights\\[1pt]$\nu(x)\,w(y,x,\theta)$};

% Data -> classifier (pretrained on Data and Simulation), crossing the Simulation feed once
\gap{panelsim}{23.0}{1.2}
\draw[flow] (22.49,-4) -- (23.0,-4) -- (23.0,4.3) -- (21.3,4.3);

% joint update of phi and theta from the loss
\draw[dashedupdate] (loss.west) -- (nu.east);
\gap{panelgen}{10.75}{1.2}
\coordinate (updatenode) at (10.75,4.6);
% \draw[dashedupdate] (updatenode) -- (11.55,-4) -- (theta.west);
\draw[dashedupdate] (updatenode) |- (theta.west);
\fill[omburgundy] (updatenode) circle (2.2pt);
\node[update,anchor=south] at ([yshift=0.2cm]updatenode) {Joint\\Update};   % along the branch
% ---- level headers and background panels (Monte Carlo / Nature x particle / detector) ----
% The Monte Carlo / Nature seam is at half height and the other seam on the centre column,
% so that the four colours cover equal areas.
% \node at (7.2,6.195) {Particle Level};
% \node at (20.3,6.195) {Detector Level};
\coordinate (bbsw) at (current bounding box.south west);
\coordinate (bbne) at (current bounding box.north east);
\begin{scope}[on background layer]
 \fill[panelgen] let \p1=(bbsw),\p2=(bbne) in ({\x1-0.3cm},{0.5*\y1+0.5*\y2}) rectangle (14cm,{\y2+0.3cm});
 \fill[panelsim] let \p1=(bbsw),\p2=(bbne) in (14cm,{0.5*\y1+0.5*\y2}) rectangle ({\x2+0.3cm},{\y2+0.3cm});
 \fill[paneltruth] let \p1=(bbsw),\p2=(bbne) in ({\x1-0.3cm},{\y1-0.3cm}) rectangle (14cm,{0.5*\y1+0.5*\y2});
 \fill[paneldata] let \p1=(bbsw),\p2=(bbne) in (14cm,{\y1-0.3cm}) rectangle ({\x2+0.3cm},{0.5*\y1+0.5*\y2});
 \path let \p1=(bbsw),\p2=(bbne) in \pgfextra{\pgfmathparse{0.5*\y1+0.5*\y2}\typeout{SEAMY \pgfmathresult}%
   \pgfmathparse{0.5*\x1+0.5*\x2}\typeout{SEAMX \pgfmathresult}};
\end{scope}
\end{tikzpicture}}
\caption{Schematic of Profile AUSSIE. The particle-level network assigns a weight $\nu(x)$ for the paired detector-level Simulation, now including the response correction $\nu(x)\,w(y,x,\theta)$. We train a detector-level classifier between Data and Simulation to estimate $r(y)$. The dashed red arrows denote joint updates of the $\nu$ network parameters and the nuisance parameter $\theta$ to minimize $\mathcal{L}_{\text{AUSSIE}}[\nu,\theta]$; the parameters of the pretrained response reweighter remain fixed. The fit aims to reproduce the Data with the Reweighted Simulation, while the Reweighted Generation provides the unfolded particle-level distribution.}
\label{fig:profile-aussie-schematic}
\end{figure*}

The target of the $\theta$ update moves with the critic, which is retrained at every minibatch. With a constant learning rate, $\theta$ keeps fluctuating around its optimum, and each update perturbs the generator, which then trains against a changing response. We therefore split the training into a search and a fixed phase. In the search phase, after an optional warm-up at $\bar\theta$, $\theta$ is trained together with the generator, and its value after every update is averaged over the later part of the phase~\cite{Polyak_1992}. At the end of the search phase, $\theta$ is fixed at this average, $w(y,x,\theta)$ is evaluated at this value for every simulated event, and the remaining epochs train the generator and the critic with these fixed response weights. Altogether this defines three steps:
\begin{enumerate}
\item Critic update (detector level): For $n_c$ steps, with
$(\nu,\theta)$ fixed, train $c$ to maximize the KR-dual of
$W_1(\qt_\theta,p)$, using effective weights on Simulation, unit weights
on Data, and the gradient penalty from Eq.~\eqref{eq:gp}.

\item Generator and nuisance update (particle level and response): For $n_g$ steps, with $c$ fixed, train $\nu$ and, during the search phase, $\theta$ to minimize the same estimate; the gradient reaches $\theta$ through $w(y,x,\theta)$ as in Eq.~\eqref{eq:pran-theta-grad}.

\item Nuisance freeze: At the end of the search phase, fix $\theta$ at the average of its search-phase values, evaluate $w(y,x,\theta)$ there, and continue with steps 1 and 2 at
fixed $\theta$.
\end{enumerate}

\subsection{Profile AUSSIE}
\label{sec:profile-aussie}

Profile AUSSIE uses a fixed detector-level classifier and an adversary-free consistency loss. Starting from the $\theta$-dependent forward relation in Eq.~\eqref{eq:forward-nuisance}, the target relation for Profile AUSSIE can be re-derived as
\begin{align}
    \label{eq:aussie-target-profile}
    r(y) = \int q(x | y)\, w(y,x,\theta)\nu_\phi(x)\, \dd x.
\end{align}
To enforce this condition, we extend the original MLC functional from Eq.~\eqref{eq:aussie-mlc} by multiplying the particle-level reweighting by $w(y,x,\theta)$,
\begin{align}
    \begin{aligned}
        \mathcal{L}&_{\text{MLC}}[r_\psi, \nu_\phi, \theta] = \notag \\
        & \int q(x, y)
        \Big[ r_\psi(y) - w(y,x,\theta) \nu_\phi(x)\log r_\psi(y) \Big]  \; \dd x\ \dd y \; .
    \end{aligned}
    \label{eq:aussie-mlc-profile}
\end{align}
Following Sec.~\ref{sec:profile-gradient}, the nuisance parameter is treated as a sibling to the reweighting network parameters $\phi$. As before, the functional derivative with respect to the detector-level reweighting,
\begin{align}
            &\frac{\delta \mathcal{L}_{\text{MLC}}[r_\psi, \nu_\phi, \theta]}{\delta r_\psi(y)}
        = \\
        &\quad q(y) \left[ 1 - \frac{1}{r_\psi(y)} \int q(x | y)\, w(y,x,\theta)\nu_\phi(x)\, \dd x \right],
    \label{eq:aussie-grad-profile}
\end{align}
vanishes everywhere on the support of $q(y)$ only when Eq.~\eqref{eq:aussie-target-profile} is satisfied, so we use its RKHS norm as the loss. Accordingly, Eq.~\eqref{eq:aussie-gauss} is updated to
\begin{align}
            \mathcal{L}_{\text{AUSSIE}}[\nu_\phi, \theta]
        =
        &\mathbb{E}_{q(x,y)\, q(x',y')}\Bigg[
        \left( 1 - \frac{w(y,x,\theta)\nu_\phi(x)}{r_\psi(y)} \right)
          \notag \\
          K(y, y')
        &\left( 1 - \frac{w(y',x',\theta)\nu_\phi(x')}{r_\psi(y')} \right)\Bigg].
    \label{eq:aussie-gauss-profile}
\end{align}
This loss is the AUSSIE instantiation of the general loss $\mathcal{D}$ from Eq.~\eqref{eq:profile-joint} and is minimized jointly with respect to $\phi$ and $\theta$, keeping $r_\psi(y)$ and $w(y,x,\theta)$ fixed, as illustrated in Fig.~\ref{fig:profile-aussie-schematic}. In practice, it can be beneficial to use different optimization algorithms and/or learning rates for $\theta$ and $\phi$. In particular, weight decay should not be applied to $\theta$, and large momentum values can delay convergence.

Unlike in Profile RAN, the target of this descent is fixed since $r_\psi$ is pretrained and frozen, so the loss is stationary and its gradient vanishes as the consistency condition is approached. Vanilla stochastic gradient descent at a constant learning rate therefore lets $\theta$ settle at its optimal value. To regularize the solution $\nu_\phi$, we also add the curvature penalty of Eq.~\eqref{eq:curv}, evaluated on $\log\nu_\phi$, to the loss for the results below.

\section{Gaussian Toy Example}
\label{sec:gauss}

We first consider a synthetic Gaussian problem with a one-dimensional particle-level observable combining two noisy detector channels. We generate events as
\begin{align}
\label{eq:gauss-gen}
Y_{i1} &= X_i + Z_{i1} \notag \\
Y_{i2} &= X_i + \theta Z_{i2} \notag \\
\text{with}& \quad
X_i\sim\mathcal{N}(\mu,\sigma^2) \qquad
Z_{i1,2}\sim\mathcal{N}(0,1) \; .
\end{align}
The nuisance parameter $\theta$ enters only the second channel, corresponding to measuring the same quantity twice with different resolutions. We know the differentiable closed-form Gaussian kernel $q(y| x,\theta)$ and hence a closed-form response ratio. Taking $q(\theta)=\delta(\theta-\bar\theta)$, i.e. a nominal $\bar\theta$, it reads
\begin{align}
\label{eq:gauss-w}
w(y_2,x,\theta) = \frac{\bar\theta}{\theta}\,
\exp\!\left[-\frac{(y_2-x)^2}{2}\,
\left(\frac{1}{\theta^2}-\frac{1}{\bar\theta^2}\right)\right].
\end{align}
The first channel $Y_1$, whose noise is shared between the Simulation and the Data, does not contribute. We use this analytic $w$ throughout this section. Profile RAN and Profile AUSSIE use its closed form, both for the gradient in $\theta$ and at fixed $\theta$, and keep $\theta$ within $[0.8,2.0]$. Profile \textsc{OmniFold} evaluates it on the grid given below.\medskip

\subsection{Dataset}

We generate a sample of 2M events following Eq.~\eqref{eq:gauss-gen} with $\mu=0$ and $\sigma=1$. The noise variables $Z_{i1}$ and $Z_{i2}$ are drawn once per event, so that the response can be re-evaluated at any $\theta$ on the same events.

We split the event sample into two halves of 1M events. The first provides the Monte Carlo (Generation and Simulation), with $\bar\theta=\resultGaussThetaMC$. The second provides the actual data samples (Truth and Data), with $\theta_{\text{data}}=\resultGaussThetaTrue$; its events carry the weight $e^{0.8x}$, normalized to unit mean, so that the weighted particle-level spectrum is $\mathcal{N}(0.8,1)$, equal in distribution to sampling with $\mu=0.8$. This particle-level mean shift from $0$ to $0.8$ constitutes the Generation-Truth mismatch that the generator must correct. The channel-2 noise mismatch from $\resultGaussThetaMC$ to $\resultGaussThetaTrue$ constitutes the mis-specification that the nuisance profiling must absorb.

Each half is divided into training, validation and test splits of $60\%$, $10\%$ and $30\%$. We train all methods on the training split, use the validation split for early stopping and model selection, and evaluate them on the test split. To separate the variation between trainings from that between statistically independent datasets, we generate five realizations of the full dataset with different random seeds and train every method five times on each, with different initialization and minibatch seeds. All tables give the mean and the standard error over these 25 trainings.\medskip

\begin{figure*}
\includegraphics[width=0.49\linewidth]{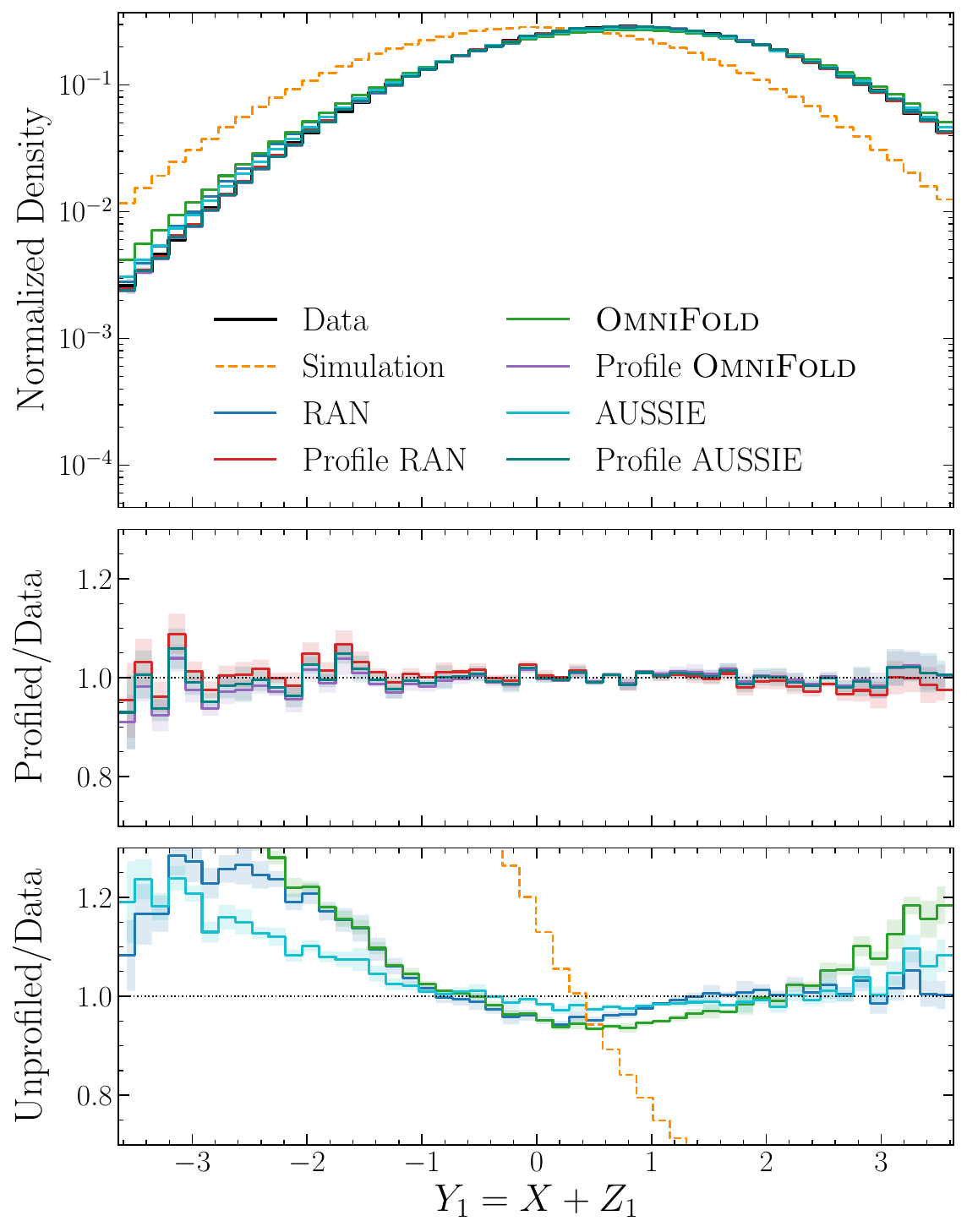}
\hfill
\includegraphics[width=0.49\linewidth]{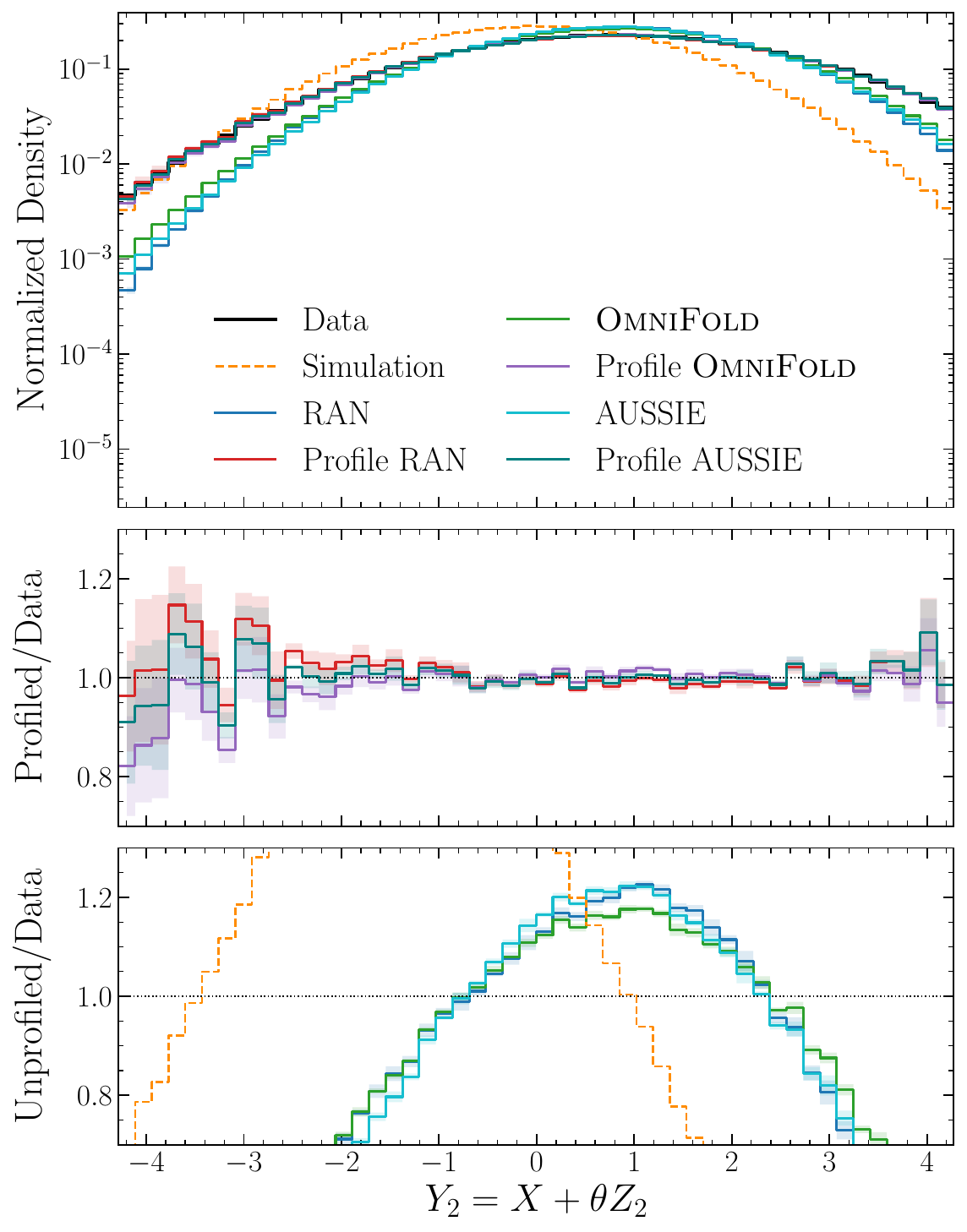}
\caption{Detector-level closure for the Gaussian example, for the nuisance-independent channel (left) and the nuisance-dependent channel (right). Histograms show the density estimates of the Data and of the unweighted Simulation, together with the reweighted Simulation from (Profile) \textsc{OmniFold}, (Profile) RAN, and (Profile) AUSSIE. All histograms are normalized to unit density. The middle panel shows the ratio of the profiled methods  to the Data, the bottom panel the ratio of the unprofiled methods and of the unweighted Simulation to the Data. The curves are the means over five dataset realizations of the mean over five trainings each, and the bands their standard error over the realizations, which includes the statistical fluctuations of the Data as well as the spread between trainings.}
\label{fig:gauss-detector}
\end{figure*}

\subsection{Network Implementation}

All networks are implemented in PyTorch~\cite{Paszke:2019xhz}. \textsc{OmniFold} uses ten iterations. Each step trains its classifier, a neural network with three hidden layers of $50$ nodes each with ReLU, with Adam at learning rate $10^{-3}$ and minibatches of $10^4$ events, for at most five epochs with early stopping (patience $3$). The classifiers are warm-started across iterations, and the weights are clipped at $10$. Profile \textsc{OmniFold} follows the original implementation of Ref.~\cite{Zhu:2025uyn}: the same classifiers are trained for at most $20$ epochs with patience $3$, for ten iterations, and the $M$-step of Eq.~\eqref{eq:gridsearch} is evaluated on $30$ uniformly spaced values in $[1.0,2.0]$. It is started from each of $\theta^{(0)}\in\{1.0,1.1,\ldots,1.9\}$, and the solution with the highest goodness of fit is kept.

The generator of (Profile) RAN processes the one-dimensional particle-level input through three fully connected layers of $50$ nodes each with Leaky ReLU activations~\cite{maas2013rectifier} (slope $0.2$) and batch normalization, followed by a linear head and the positive-definite activation $L(s)=1+\log\!\big(\text{softplus}(s)+e^{-1}\big)$~\cite{pmlr-v15-glorot11a}. The critic processes the two-dimensional detector-level input through three fully connected layers of $50$ nodes each with Leaky ReLU activations and layer normalization, terminating in a scalar head clamped to $[-10,10]$. Both networks are optimized with RMSProp~\cite{Tieleman:2012,henderson2018didoptimumgoempirical} at learning rate $2\times10^{-4}$ and batch size $8192$ for $500$ epochs ($620$ for Profile RAN), alternating $n_c=3$ critic steps and $n_g=2$ generator steps~\cite{Arjovsky:2017fjr}, with gradient norms clipped to $1$ and gradient-penalty strength $\lambda=10$. The generator output is clipped to $[0,10]$.

In each batch the Simulation weights are rescaled to unit mean while the Data events keep their sample weights, and the weight penalty of Eq.~\eqref{eq:wpen} uses $\lambda_\mu=1$ and $\lambda_\sigma=0.1$. Every $10$ epochs the generator is scored by the VLC divergence (see Eq.~\eqref{eq:vlc}) between the reweighted Simulation and the Data in $20\times20$ quantile bins of $(Y_1,Y_2)$ on the validation split, and the best-scoring checkpoint is kept, so that model selection uses detector-level information only.

For Profile RAN, $\theta$ starts at $\bar\theta$ and is trained from the first epoch by Adam at learning rate $10^{-3}$. After $170$ epochs it is fixed at its average over epochs $11$ to $170$, and the remaining $450$ epochs train at this fixed value. The adversarial term uses the differentiable normalization of Sec.~\ref{sec:profileran}, the curvature penalty of Eq.~\eqref{eq:curv} has $\lambda_c=10$ and $h=0.1$, and the checkpoint is selected among the current generator, its three moving averages and the five-checkpoint average. The curvature strengths of Profile RAN and Profile AUSSIE were chosen from an order-of-magnitude scan using the VLC divergence between Simulation and Data; all other settings were not tuned. The length of the averaging window was set from the $\theta$ trajectories of earlier trainings, in which $\theta$ settles early in the search phase and then fluctuates around its final value with little correlation from one epoch to the next.

AUSSIE and Profile AUSSIE use detector-level classifiers $r_\psi$ with identical settings and seeds, so that the two differ only by the response weight. The classifier processes $(Y_1,Y_2)$ through three fully connected layers of $50$ nodes each with SiLU activations and layer normalization and is trained to separate Data from Simulation with a binary cross-entropy in which each class is normalized to unit weight. The network output is taken directly as $\log r_\psi$. The reweighting network $\nu_\phi$ processes $X$ through three fully connected layers of $50$ nodes each with SiLU activations, followed by a linear output read as $\log\nu_\phi$. The classifier $r_\psi$ is optimized with Adam at learning rate $5\times10^{-3}$ and batch size $512$ for at most $50$ epochs with early stopping (patience $10$). The reweighting network $\nu_\phi$ uses RAdam at learning rate $10^{-3}$, no weight decay, and batch size $2048$ for at most $200$ epochs, with early stopping on the validation loss (patience $20$), restoring the best epoch. The RKHS objective is evaluated on detector-level pairs with the kernel matrix diagonal set to zero and the double sum normalized by $B(B-1)$, and the kernel width is the median pairwise distance in the minibatch. Inside the loss, $\nu_\phi$, and for Profile AUSSIE also the product $\nu_\phi w$, is capped at $10$. The resulting weights are clipped to $[0,10]$ and rescaled to unit mean over the Simulation. For Profile AUSSIE, $\theta$ starts at $\bar\theta$ and is updated at every minibatch step together with $\phi$, by stochastic gradient descent with learning rate $10^{-2}$, without momentum or weight decay, and kept within $[0.8,2.0]$. We add the curvature penalty of Eq.~\eqref{eq:curv} with $\lambda_c=1$ and $h=0.1$.\medskip

\subsection{Results}

Figure~\ref{fig:gauss-detector} shows the detector-level reweighing. Closure on this level is the objective for all unfolding methods. The unprofiled methods are tied to the mis-specified nominal nuisance $\bar\theta$ and cannot fit $Y_1$ and $Y_2$ simultaneously. In the nuisance-dependent channel $Y_2$, their spectra remain too narrow. Even in $Y_1$, where the nominal detector resolution is correct, the unprofiled reweightings deviate from Data in the tails because they attempt to compensate for the large mismatch in $Y_2$. In contrast, the profiled methods, which have the freedom to modify $\theta$, fit both channels to within a few percent, with larger deviations only in the sparsely populated tails.

\begin{figure}[t]
\includegraphics[width=\linewidth]{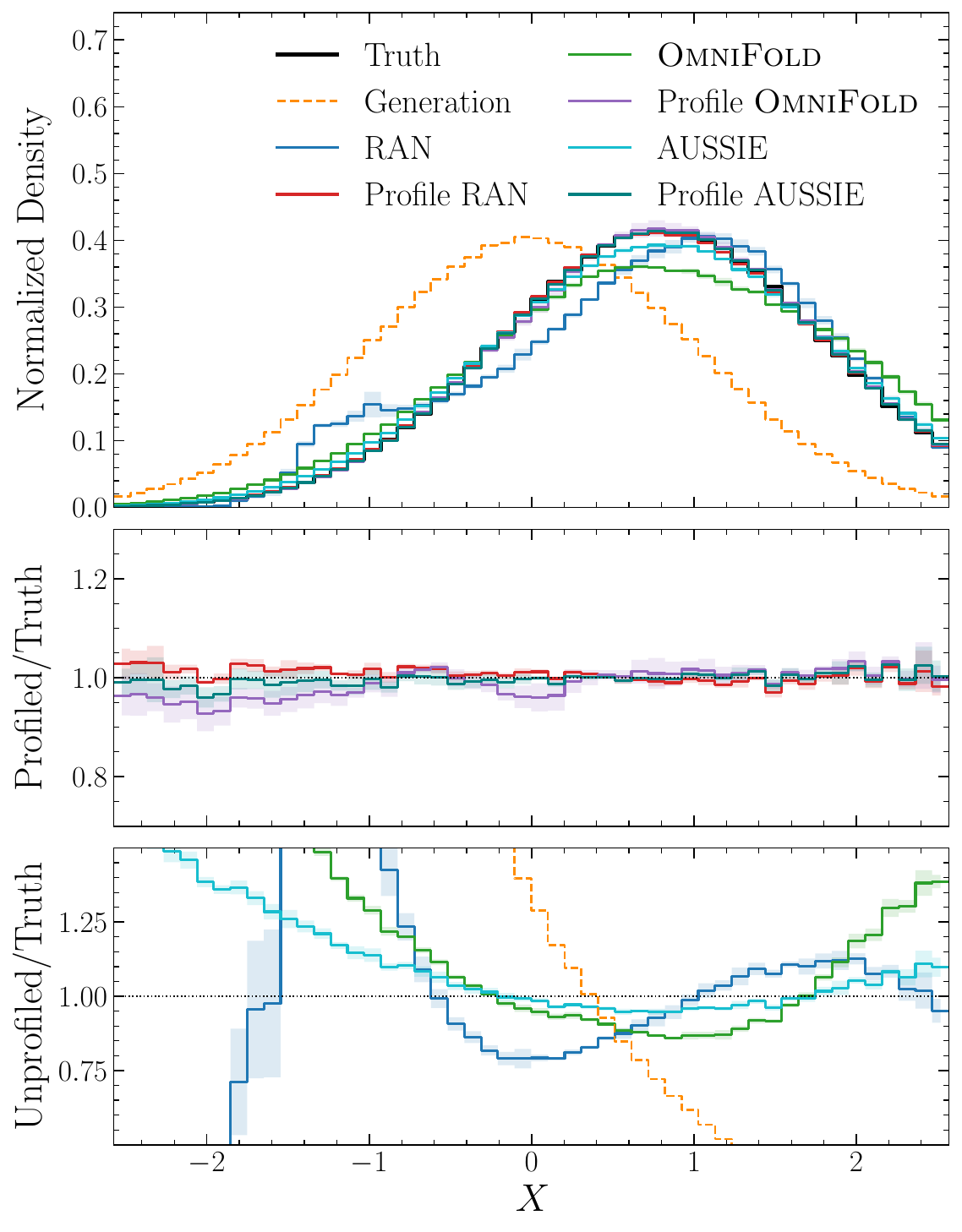}
\caption{Unfolded results for the Gaussian example at particle level, as a function of the particle-level quantity $X$ of Eq.~\eqref{eq:gauss-gen}. Histograms show the density estimates of the Truth and of the unweighted Generation, together with the reweighted Generation from (Profile) \textsc{OmniFold}, (Profile) RAN, and (Profile) AUSSIE. All histograms are normalized to unit density. The curves are the means over five dataset realizations of the mean over five trainings each, and the bands their standard error over the realizations, which includes the statistical fluctuations of the Data as well as the spread between trainings.}
\label{fig:gauss-particle}
\end{figure}

In Fig.~\ref{fig:gauss-particle} we show the unfolded particle-level distributions for Profile RAN and Profile AUSSIE and the baseline methods with the unweighted Generation included for reference. RAN, AUSSIE, and \textsc{OmniFold} compensate for the broader $Y_2$ distribution by distorting the particle-level spectrum and fail to recover the Truth. Each of them exhibits deviations above 30\% in the tails. Moreover, the non-profiled unfoldings do not agree with one another. Their shapes are largely determine the different total effective regularization of each method.

In contrast, all three profiled methods recover the nuisance parameter, with
\begin{align}
  \widehat\theta &=1.492\pm0.016
  \qquad \text{Profile \textsc{OmniFold}} \notag \\
  \widehat\theta &=1.540\pm0.014
  \qquad \text{Profile RAN} \notag \\
  \widehat\theta &= 1.523\pm0.031
  \qquad \text{Profile AUSSIE} \; ,
\end{align}
quoting mean and standard deviation over the trainings. They also reproduce the Truth spectrum to within a few percent. The two gradient-based estimates lie above $\theta_\text{data}=\resultGaussThetaTrue$ because with the nominal Simulation, the response ratio of Eq.~\eqref{eq:gauss-w} has a finite variance only for $\theta<\sqrt{2}\,\bar\theta$, so its minibatch estimates are heavy-tailed near $\theta_\text{data}$. Meanwhile, the $M$-step of Profile \textsc{OmniFold} averages over the full Simulation.

\begin{table}[t]
  \centering
\begin{tabular*}{\linewidth}{@{\extracolsep{\fill}}l l}
\toprule
Method & VLC Divergence ($\times 10^{3}$) \\
\midrule
Generation (No Reweighting) & $127.187$ \\
\textsc{OmniFold}
& $7.070 \pm 0.211$ \\
RAN
& $20.915 \pm 2.783$ \\
AUSSIE
& $1.311 \pm 0.117$ \\
\midrule
Profile \textsc{OmniFold}
& $0.557 \pm 0.054$ \\
Profile RAN
& $0.153 \pm 0.016$ \\
Profile AUSSIE
& $0.218 \pm 0.027$ \\
\bottomrule
\end{tabular*}
\caption{VLC divergence between the unfolded spectra and the Truth for the Gaussian example, lower is better. Uncertainties are the standard error of the mean over $25$ trainings, five on each of five dataset realizations. The unweighted Generation is also averaged over the realizations.}
\label{tab:gauss}
\end{table}

In addition to visual comparisons, we quantify the agreement between distributions with the VLC divergence~\cite{Cam_1986,Vincze_1981,Melbourne_2020,nishiyama2022relationstightboundssymmetric}, also referred to as the triangular discriminator, which for two probability distributions $p$ and $q$ over real numbers is defined as
\begin{align}
\label{eq:vlc}
\Delta(p, q) = \frac{1}{2}
\int \frac{\left( p(z) - q(z) \right)^2}{p(z) + q(z)} \, \dd z \; .
\end{align}
In Table~\ref{tab:gauss} we report the VLC divergence between the Truth and the unfolded distributions. All nuisance-aware methods substantially outperform the nuisance-agnostic ones. Profile \textsc{OmniFold} is about three times higher than Profile RAN and Profile AUSSIE but still below every non-profiled approach.

\section{CMS Open Data}
\label{sec:cms}

Next, we consider dijet production at the LHC. As the detector acts locally, we assume the two jet momenta to be smeared independently, by an amount approximately known from simulation. Of the numerous nuisance parameters in this simulation, we consider the jet-energy resolution scale, defined as the multiplicative factor by which the resolution in the Data differs from its nominal value in the Simulation.

For the approximately balanced dijet system the difference of the two jet momenta is highly sensitive to this resolution, while remaining insensitive to the underlying momentum spectrum; we therefore unfold the joint distribution of the sum and difference of the jet momenta while profiling the resolution nuisance,
\begin{align}
Y_{1} &=  p_{T,1}^\text{cor} + p_{T,2}^\text{cor} \notag \\
Y_{2} &=  p_{T,1}^\text{cor} - p_{T,2}^\text{cor} \notag \\
X &=  p_{T,1}^\text{gen} + p_{T,2}^\text{gen} \; .
\label{eq:cms_obs}
\end{align}
Here $p_T^\text{gen}$ is the transverse momentum of a generator-level jet and
$p_T^\text{cor}$ that of its matched reconstructed jet after the resolution correction
\begin{align}
p_T^\text{cor} = p_T^\text{gen} + \theta\,\big(p_T^\text{reco} - p_T^\text{gen}\big) \; ,
\label{eq:cms_cor}
\end{align}
which scales the deviation of the reconstructed from the generated momentum by $\theta$, so that $\theta=1$ corresponds to the response of the CMS detector simulation. The jet Data is generated at $\theta_{\text{data}}=\resultCMSthetaTrue$, with the nominal value $\bar\theta=\resultCMSthetaMC$.\medskip

\noindent

\subsection{Dataset}

\begin{figure*}[t]
\includegraphics[width=0.49\linewidth]{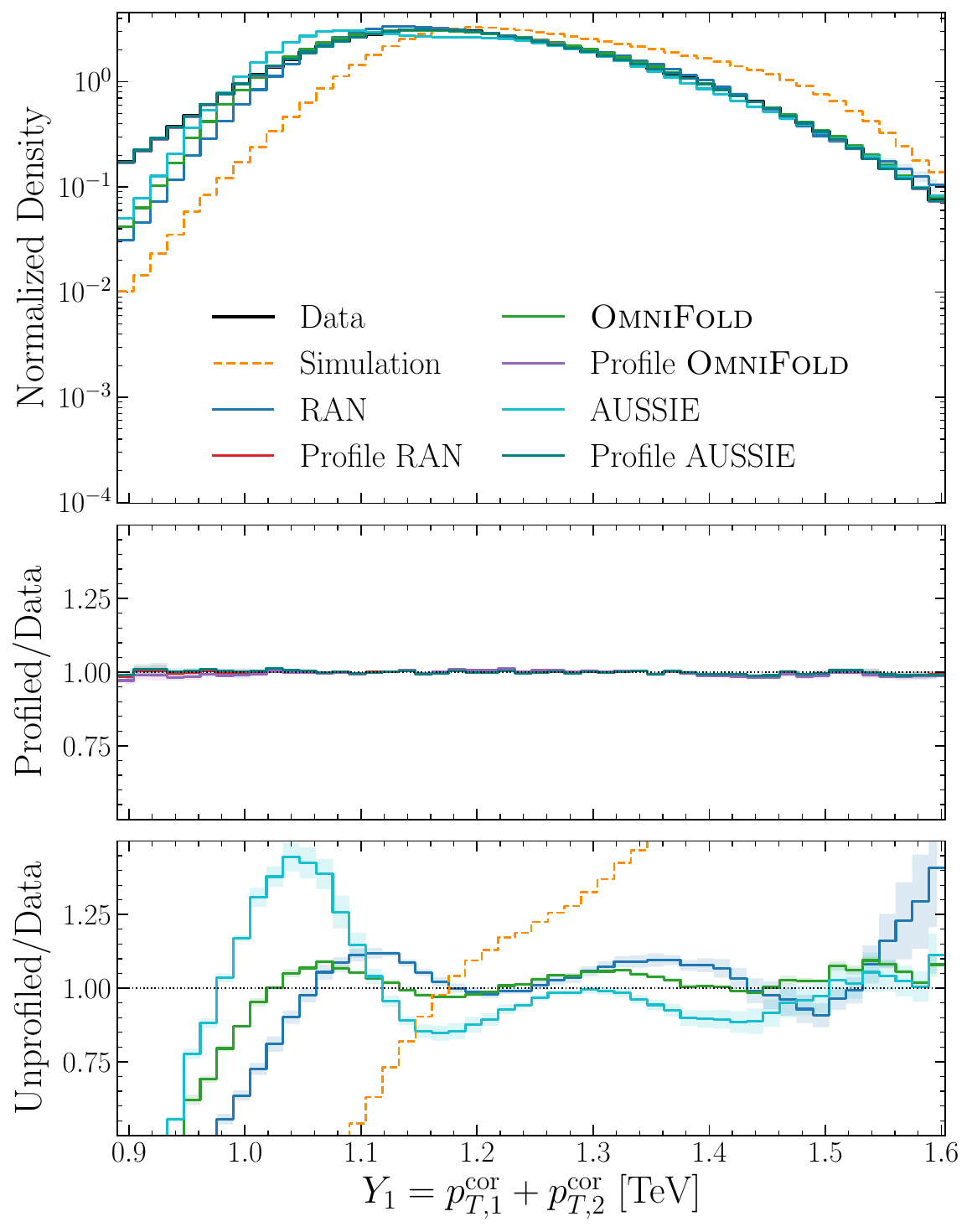}
\hfill
\includegraphics[width=0.49\linewidth]{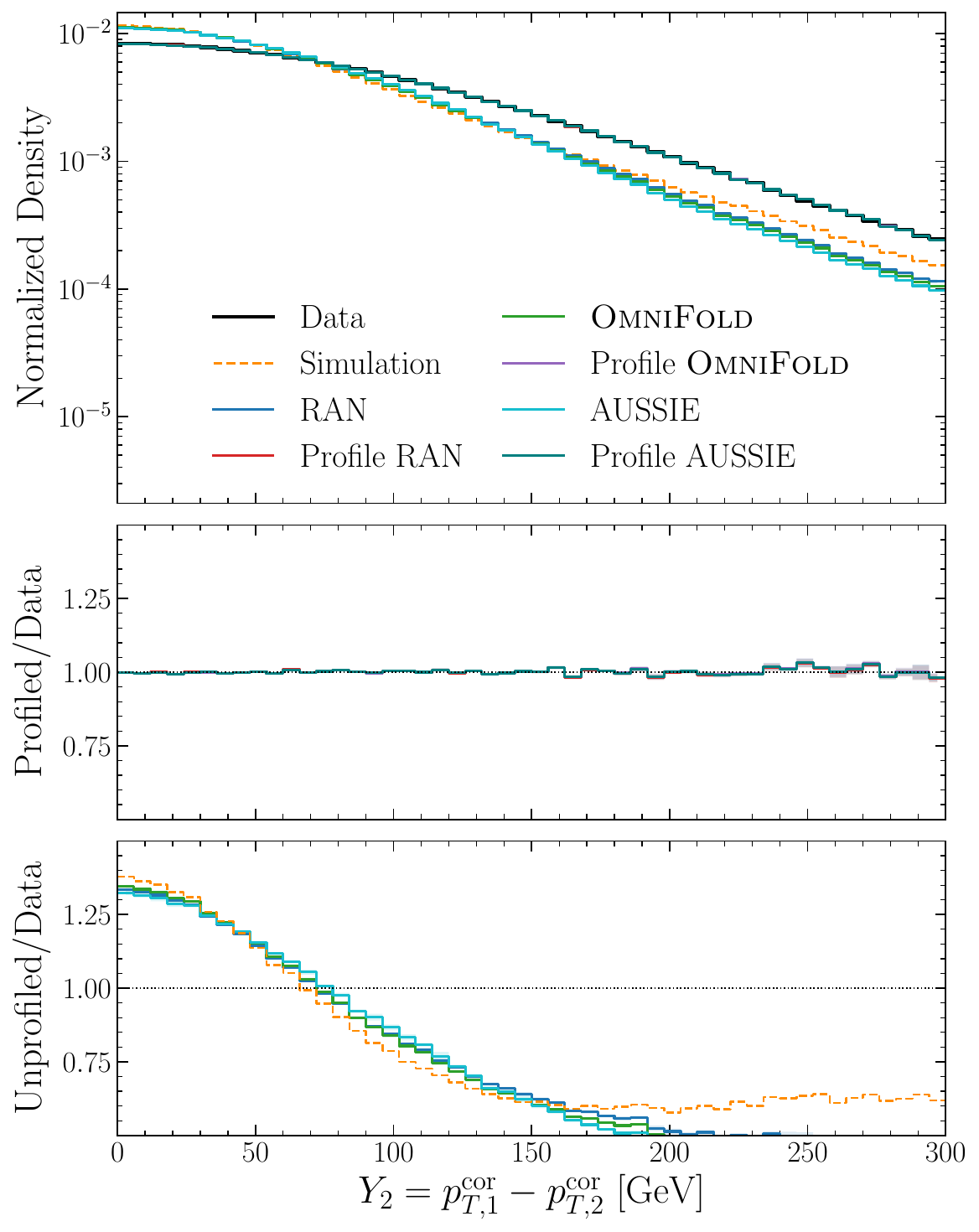}
\caption{Results for the CMS Open Data showing the detector level observables from Eq.~\eqref{eq:cms_obs}. Histograms show the density estimates of Data and Simulation, and the reweighted Simulation from (Profile) \textsc{OmniFold}, (Profile) RAN, and (Profile) AUSSIE. All histograms are normalized to unit density. The middle panel shows the ratio of the profiled methods to the Data, the bottom panel the ratio of the unprofiled methods and of the unweighted Simulation to the Data. The curves are the means over five dataset realizations of the mean over five trainings each, and the bands their standard error over the realizations, which includes the statistical fluctuations of the Data as well as the spread between trainings.}
\label{fig:cms-detector}
\end{figure*}

We use events for which two generator-level jets satisfy
\begin{align}
  500\ \text{GeV} < p^{\text{gen}}_T &< 1000\ \text{GeV} \notag \\
  \text{and} \qquad
  |\eta^{\text{gen}}| &< 2.4 \; ,
\end{align}
and pass the jet-quality requirement. This leaves around $3$M dijets. The two jets are identified at reconstruction level and paired with their generator-level counterparts by requiring $\Delta R < 0.5$ between the generated and reconstructed jet axes. The labels $1,2$ in Eq.~\eqref{eq:cms_obs} refer to the leading and subleading pair as determined by $p_T^\mathrm{cor}$. Therefore, as seen in the right panels of Fig.~\ref{fig:cms-detector}, the difference at the detector level $Y_2$ is non-negative.

While the Data consists of all events, the Monte Carlo Generation and Simulation are obtained by importance-resampling the same events with replacement, with weight $\propto x\,e^{x}$ ($x$ in TeV). This induces the Generation--Truth mismatch, such that the two samples share the particle-level events but differ in their detector response. For the fixed-response methods we use the nominal Simulation, with $\theta=\bar\theta$ for every event. The profiled methods use a Simulation in which $\theta$ is drawn independently for each event from
\begin{align}
  q(\theta)=\text{Uniform}[1.0,2.3] \; ,
\end{align}
defining $q(y| x)$ through Eq.~\eqref{eq:qprior}; this range contains the searched range $[1.0,2.0]$. This draw is the only difference between the two versions, the events and the splits are identical. Both samples are divided into training, validation and test splits of $60\%$, $10\%$ and $30\%$, as in Sec.~\ref{sec:gauss}.

All network inputs are standardized: the particle-level input with the mean and standard deviation of the Simulation training split, and the detector-level inputs with those of the Data training split. As in Sec.~\ref{sec:gauss}, we use five dataset realizations with five trainings each. Every realization draws its own importance resampling of the Generation and Simulation, its own splits and its own values of $\theta$ from $q(\theta)$, while the Data always consist of all events; the response correction below is trained separately for every realization.\medskip

\subsection{Network Implementation}

The response correction is learned with the classifier of Eq.~\eqref{eq:w-func-loss}, which takes $(Y_1,Y_2,X,\theta)$ as input. For every minibatch, each event receives a value $\theta$ drawn from $q(\theta)$ and enters both classes, once with its detector-level values computed at $\theta$, and once with them computed at an independent draw in the second expectation.

The classifier has three hidden layers of $50$ nodes each with SiLU activations and layer normalization. It is trained with Adam (learning rate $10^{-3}$, minibatches of $5000$ events) on an unweighted binary cross-entropy for at most $100$ epochs, with early stopping (patience $10$) on a random half of the events held out for validation. It uses the particle-level events of the sample before the Generation--Truth resampling, and no detector-level Data. Ten independently trained classifiers are combined by the median of their ratios, and $w$ is clipped to $[0,20]$. On the Simulation, the per-event $w$ values are winsorized at the $99$th percentile for each value of $\theta$ at which it is used. The classifiers are trained separately for every dataset realization. At the fitted value the correction is mild.

\textsc{OmniFold} uses ten iterations. Each step trains its classifier for one epoch using a neural network with three hidden layers of $50$ nodes each with ReLU, Adam with learning rate $10^{-3}$, and minibatches of $10^4$ events. The classifiers are warm-started across iterations, and the weights are clipped at $10$. Profile \textsc{OmniFold} follows the original implementation as in Sec.~\ref{sec:gauss}, started from each of $\theta^{(0)}\in\{1.0,1.1,\ldots,1.8\}$, with the $M$-step evaluated on $33$ uniformly spaced values in $[1.0,1.9]$, the spacing of the original implementation within the range of $q(\theta)$.

For RAN and Profile RAN, the generator and critic architectures and the optimizer settings are those of the Gaussian study in Sec.~\ref{sec:gauss}, with the following differences. Both use minibatches of $2048$ events and score the checkpoint after every epoch; RAN is trained for $100$ epochs and Profile RAN for $26$. For Profile RAN, the weight-penalty strengths are $\lambda_\mu=10$ and $\lambda_\sigma=1$, and the curvature penalty of Eq.~\eqref{eq:curv} has $\lambda_c=0.1$ and $h=0.1$. The nuisance parameter starts from $\bar\theta$, which is kept during the first epoch so that the generator starts from a standard RAN solution. It is then trained for $13$ epochs by Adam at learning rate $10^{-3}$ within $[1.0,2.0]$ and fixed at its average over the last $12$, and the remaining $12$ epochs train at this fixed value.

For AUSSIE and Profile AUSSIE, the classifier $r_\psi$ has three hidden layers of $50$ nodes each with SiLU activations and layer normalization. It is trained with Adam at learning rate $5\times10^{-4}$ and minibatches of $4096$ for at most $50$ epochs, with early stopping (patience $5$). Because the two methods use different Simulations, each trains its own $r_\psi$. The reweighting network $\nu_\phi$ has three hidden layers of $50$ nodes each with SiLU activations and batch normalization. It is trained with RAdam at learning rate $5\times10^{-4}$, without weight decay, on minibatches of $4096$ for $30$ epochs. After every epoch it is scored, as for RAN, by the detector-level VLC divergence on the validation split and the best epoch is kept. The kernel scale is fixed to $1$ in standardized units, and a weak regularization of  $10^{-3}\,\langle\nu_\phi-\log\nu_\phi-1\rangle$ is added to the loss to stabilize the weights. For Profile AUSSIE, $\theta$ starts at $\bar\theta$ and is updated at every minibatch step together with $\phi$, by stochastic gradient descent with learning rate $0.5$, without momentum or weight decay, and kept within $[1.0,2.0]$; its epoch score uses $w$ at the nearest of $31$ uniformly spaced values in this range. The curvature penalty of Eq.~\eqref{eq:curv} has $\lambda_c=0.1$ and $h=0.1$. As in the Gaussian example, $\nu_\phi$ and the product $\nu_\phi w$ are capped at $10$.\medskip

\begin{figure}[t]
\includegraphics[width=\linewidth]{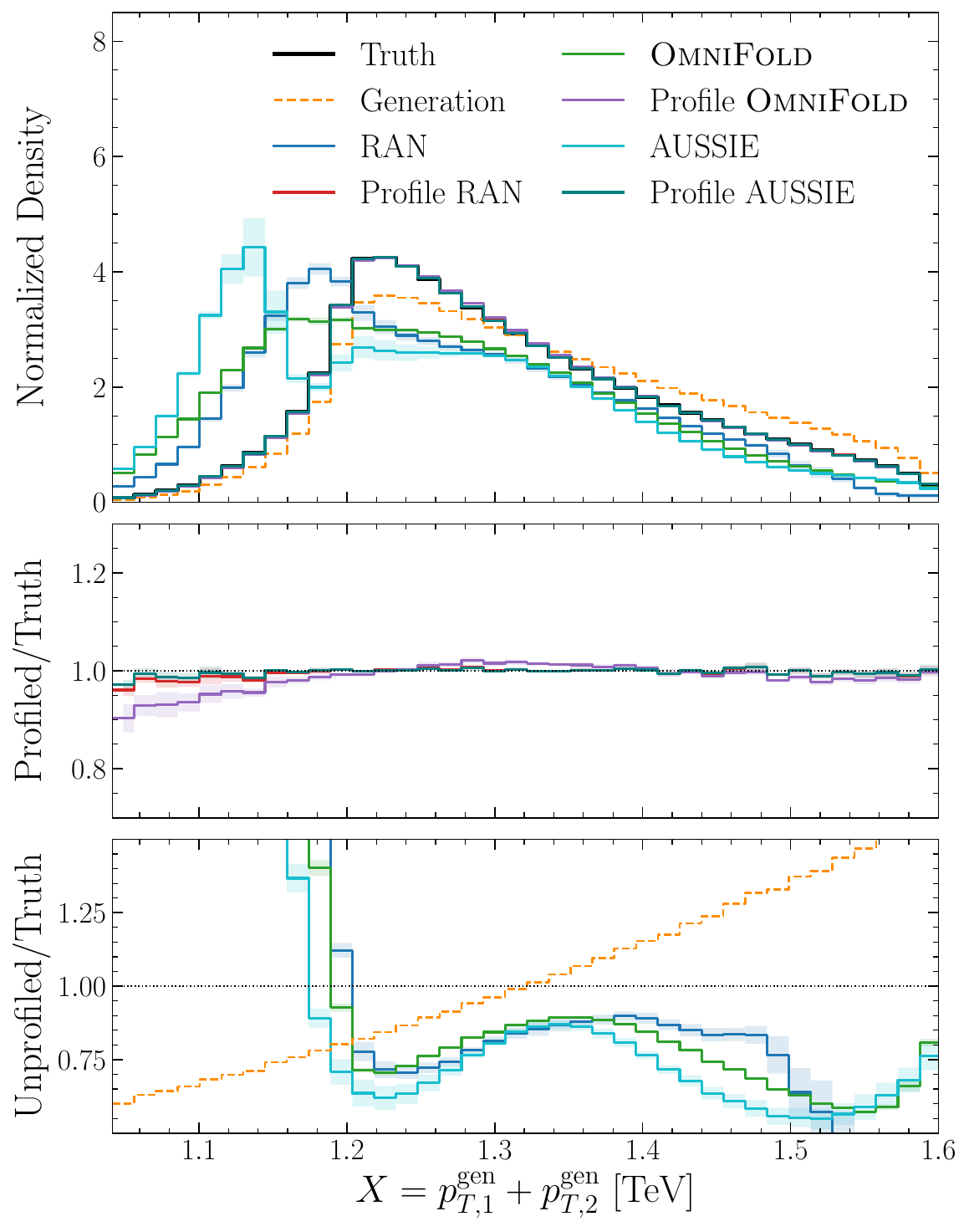}
\caption{Unfolded results for the CMS Open Data at particle level showing the particle level observable from Eq.~\eqref{eq:cms_obs}. Histograms show the density estimates of the Truth and the unweighted Generation, together with the reweighted Generation from (Profile) \textsc{OmniFold}, (Profile) RAN, and (Profile) AUSSIE. All histograms are normalized to unit density. The curves are the means over five dataset realizations of the mean over five trainings each, and the bands their standard error over the realizations, which includes the statistical fluctuations of the Data as well as the spread between trainings.}
\label{fig:cms-particle}
\end{figure}

\subsection{Results}

Figures~\ref{fig:cms-detector} and~\ref{fig:cms-particle} present the unfolded CMS Open Data results for the profiled methods (middle panels) and their fixed-response counterparts (lower panels). All three profiled methods recover the true value,
\begin{align}
  \widehat\theta&=1.704\pm0.013 
  \qquad \text{Profile \textsc{OmniFold}} \notag \\
  \widehat\theta&=1.702\pm0.006
  \qquad \text{Profile RAN} \notag \\
  \widehat\theta&=1.704\pm0.005
  \qquad \text{Profile AUSSIE} \; ,
\end{align}
quoting mean and standard deviation over the trainings. At the detector level, the resolution-sensitive difference $Y_2$, shown in the right panel of Fig.~\ref{fig:cms-detector}, cannot be changed by a particle-level reweighting with the nominal response. The fixed-response methods therefore remain as far from the Data as the unweighted Simulation. The sum $Y_1$ (left panel) is also broadened by the larger resolution, but it is sensitive to the particle-level spectrum, so the fixed-response methods absorb part of the difference by distorting $\nu(x)$. This reduces their discrepancy with Data, but they still strongly underweight the lower tail. Meanwhile, the profiled methods reproduce both observables to within about $1\%$ over most of the range, and within a few percent in the tail of $Y_2$.

\begin{table}[b!]
\begin{tabular*}{\linewidth}{@{\extracolsep{\fill}}l c c}
\toprule
\multirow{2}{*}{Method}
& \multicolumn{2}{c}{VLC Divergence ($\times 10^{3}$)} \\
\cmidrule(lr){2-3}
& $Y_1$ & $Y_2$ \\
\midrule
Simulation (No Reweighting) & $73.366$ & $20.791$ \\
\textsc{OmniFold}
& $3.672 \pm 0.040$ & $22.422 \pm 0.040$ \\
RAN
& $11.128 \pm 0.426$ & $20.551 \pm 0.353$ \\
AUSSIE
& $12.042 \pm 1.026$ & $22.706 \pm 0.350$ \\
\midrule
Profile \textsc{OmniFold}
& $0.040 \pm 0.002$ & $0.031 \pm 0.004$ \\
Profile RAN
& $0.027 \pm 0.001$ & $0.026 \pm 0.001$ \\
Profile AUSSIE
& $0.029 \pm 0.001$ & $0.026 \pm 0.001$ \\
\bottomrule
\end{tabular*}
\caption{VLC divergence ($\times10^{3}$) between the detector-level reweighted Simulation and the Data for the CMS Open Data, lower is better. Uncertainties are the standard error of the mean over $25$ trainings, five on each of five dataset realizations. The unweighted nominal Simulation is also averaged over the realizations.}
\label{tab:cms_reco}
\end{table}

\begin{table}[b!]
\begin{tabular*}{\linewidth}{@{\extracolsep{\fill}}l l}
\toprule
Method & VLC Divergence ($\times 10^{3}$) \\
\midrule
Generation (No Reweighting) & $10.458$ \\
\textsc{OmniFold}
& $62.192 \pm 1.125$ \\
RAN
& $77.267 \pm 3.822$ \\
AUSSIE
& $118.498 \pm 7.740$ \\
\midrule
Profile \textsc{OmniFold}
& $0.166 \pm 0.018$ \\
Profile RAN
& $0.035 \pm 0.002$ \\
Profile AUSSIE
& $0.028 \pm 0.002$ \\
\bottomrule
\end{tabular*}
\caption{VLC divergence ($\times10^{3}$) between the particle-level unfolded spectra and the Truth for the CMS Open Data, lower is better. Uncertainties are the standard error of the mean over $25$ trainings, five on each of five dataset realizations. The unweighted Generation is also averaged over the realizations.}
\label{tab:cms}
\end{table}

Figure~\ref{fig:cms-particle} shows the particle-level result, where the unprofiled methods also distort the spectrum as a result of the mis-specified response. RAN, \textsc{OmniFold} and AUSSIE move events below $1.2$~TeV and end up six to eleven times further from the Truth than the unweighted Generation.

The particle-level VLC divergences of each method are shown in Tab.~\ref{tab:cms}. Profile RAN and Profile AUSSIE reproduce the Truth to within a few percent and sit five to six times below Profile \textsc{OmniFold}, whose spectrum falls $5$--$10\%$ below the Truth under $1.15$~TeV. Results for three further values of $\theta_{\text{data}}$ are reported in App.~\ref{app:extra} and reflect the same conclusions.

\section{Outlook}
\label{sec:discussion}

We have introduced Profile RAN and Profile AUSSIE as two complementary approaches to unfolding in the presence of nuisance parameters, while avoiding EM iterations. Both correct the particle-level reweighting by a multiplicative response-kernel correction when constructing the detector-level prediction. Profile RAN combines a Wasserstein generator-critic game with a gradient-based nuisance search, after which the nuisance parameter is fixed. Profile AUSSIE uses a fixed detector-level classifier and jointly minimizes a consistency loss over the particle-level reweighting and nuisance parameter, without adversary.

The methods come with different optimization challenges. Profile RAN retains a non-convex min-max game without a general monotone-convergence guarantee, and because its critic moves, its gradient-based nuisance estimate does not settle by itself, which we address by fixing it after a search phase. Profile AUSSIE removes that game but remains sensitive to the quality of the fixed detector-level ratio and the choice of comparison kernel or classifier-induced tangent kernel.

Profile RAN and Profile AUSSIE also share a few limitations. The response family must be sufficiently accurate, its nuisance parameters must be identifiable from the measured observables or auxiliary information, and the Simulation must support the required particle-level and response reweightings.

For two benchmarks, a Gaussian toy dataset and simulated CMS Open Data jets, we have shown that Profile RAN and Profile AUSSIE improve significantly on the fixed-response baselines for a small number of unfolding dimensions and a single nuisance parameter. Both also come closer to the Truth than Profile \textsc{OmniFold}, by a factor of about three in the Gaussian example and a factor five in the CMS example.  This marks a major step towards analysis-ready, simultaneous unfolding and parameter estimation. Future studies will explore how the unbinned methods can accommodate multiple nuisance parameters while also unfolding higher-dimensional phase spaces.

\section*{Acknowledgments}

We thank Jesse Thaler for many useful discussions about related topics and Krish Desai for collaboration during an early stage of this work.  

BN and USQ are supported by the U.S. Department of Energy (DOE) under Contract No. DE-AC02-76SF00515. This research used resources of the National Energy Research Scientific Computing Center (NERSC), a DOE Office of Science User Facility supported by the Office of Science of the U.S. Department of Energy under Contract No.~DE-AC02-05CH11231, under NERSC award HEP-ERCAP0035546. USQ is additionally supported by a Stanford Knight-Hennessy Fellowship.

AO and TP are supported by the Deutsche Forschungsgemeinschaft (DFG, German Research Foundation) under grant 396021762 – TRR 257: Particle Physics Phenomenology after the Higgs Discovery. We acknowledge support by the state of Baden-W\"urttemberg through bwHPC and the German Research Foundation (DFG) through grant INST 35/1597-1 FUGG.

\section*{Data and Code Availability}
\label{app:code}

All data and code necessary to reproduce the results presented in this paper are made publicly available on GitHub at \url{https://github.com/umarsqureshi/profile-unfolding}.
The CMS Open Data dijets dataset used for this study is hosted on Zenodo~\cite{komiske_2019_3364139}.

\section*{AI Usage Statement}
\label{app:AI}
We acknowledge the use of Claude Code (Anthropic) for generating and orchestrating a portion of the code used for this study, and for help editing the manuscript. We have verified and take full responsibility for the content of this publication.

\appendix

\section{Additional Results}
\label{app:extra}

\begin{table*}[t]
\centering
\begin{tabular*}{0.99\linewidth}{@{\extracolsep{\fill}}c cccccc}
\toprule
& \multicolumn{6}{c}{VLC Divergence ($\times 10^{3}$)} \\
\cmidrule{2-7}
$\theta_{\text{data}}$ & RAN & Profile RAN & \textsc{OmniFold} & Profile \textsc{OmniFold} & AUSSIE & Profile AUSSIE \\
\midrule
$1.5$ & $43.89 \pm 3.60$ & $0.028 \pm 0.003$ & $34.39 \pm 1.18$ & $0.149 \pm 0.025$ & $88.98 \pm 14.87$ & $0.0190 \pm 0.0005$ \\
$1.8$ & $65.12 \pm 4.94$ & $0.031 \pm 0.005$ & $71.11 \pm 0.99$ & $0.105 \pm 0.019$ & $139.64 \pm 27.02$ & $0.019 \pm 0.001$ \\
$1.9$ & $89.83 \pm 16.37$ & $0.034 \pm 0.004$ & $83.14 \pm 0.57$ & $0.202 \pm 0.026$ & $158.85 \pm 25.75$ & $0.025 \pm 0.005$ \\
\midrule
$1.7$ & $71.82 \pm 6.98$ & $0.026 \pm 0.003$ & $59.74 \pm 1.65$ & $0.168 \pm 0.020$ & $116.81 \pm 22.12$ & $0.022 \pm 0.002$ \\
\midrule
& \multicolumn{6}{c}{Fitted Nuisance Parameter Value $\widehat\theta$} \\
\cmidrule{2-7}
$1.5$ & & $1.501 \pm 0.006$ & & $1.488 \pm 0.016$ & & $1.503 \pm 0.008$ \\
$1.8$ & & $1.803 \pm 0.004$ & & $1.788 \pm 0.000$ & & $1.802 \pm 0.009$ \\
$1.9$ & & $1.904 \pm 0.003$ & & $1.872 \pm 0.000$ & & $1.908 \pm 0.005$ \\
\midrule
$1.7$ & & $1.701 \pm 0.004$ & & $1.703 \pm 0.000$ & & $1.700 \pm 0.002$ \\
\bottomrule
\end{tabular*}
\caption{VLC divergence ($\times10^{3}$) between the particle-level unfolded spectra and the Truth (upper part) and fitted nuisance value $\widehat\theta$ of the profiled methods (lower part), for the example of Section~\ref{sec:cms} at several true nuisance values, all on the first dataset realization. Lower is better. Uncertainties are the standard error of the mean over three independently initialized trainings (five in the last row, the first realization of Table~\ref{tab:cms}) for the divergence, and the standard deviation over the trainings for $\widehat\theta$.}
\label{tab:cms-theta-scan}
\end{table*}

\subsection{CMS Open Data}

For CMS Open Data, we repeat the study of Section~\ref{sec:cms} at three further true nuisance values, $\theta_{\text{data}}\in\{1.5,1.8,1.9\}$, with three independently initialized trainings each on the first dataset realization and every other setting as in the main text. Table~\ref{tab:cms-theta-scan} reports the VLC divergence and the fitted nuisance value. In every case, Profile RAN and Profile AUSSIE recover $\theta_{\text{data}}$ to within $0.01$, and every profiled method improves on its fixed-response counterpart by a large factor. Profile AUSSIE has the lowest divergence for every value, $0.019$--$0.025\times10^{-3}$, followed by Profile RAN at $0.026$--$0.034\times10^{-3}$, while Profile \textsc{OmniFold} stays between $0.105$ and $0.202\times10^{-3}$, with fitted values at or one grid step below $\theta_{\text{data}}$. The unfolded spectra follow the pattern of the main text.

\subsection{Gaussian Initial Nuisance Value}
\label{app:gauss-init}

\begin{figure}[t!]
\includegraphics[width=\linewidth]{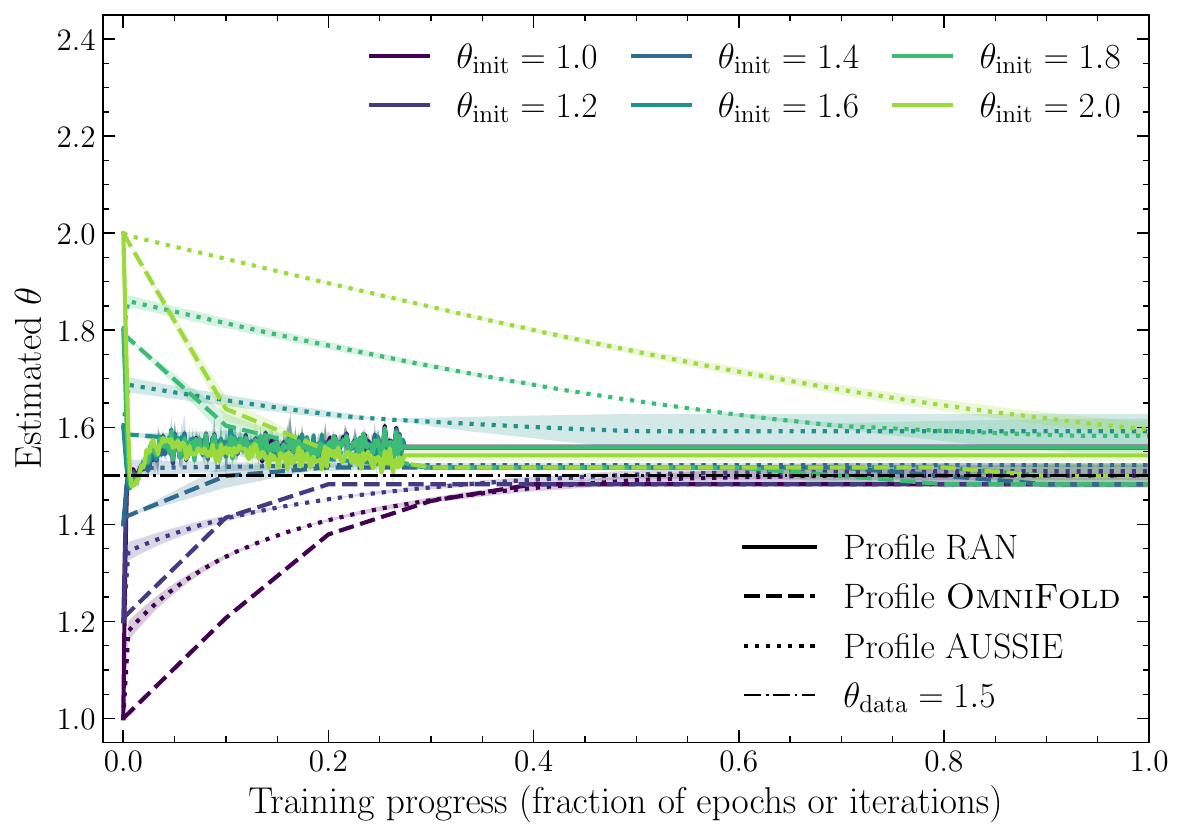}
\caption{Nuisance-parameter trajectories for the Gaussian example started from
six initial values $\theta_\text{init}$ (colour), for Profile RAN (solid), Profile
\textsc{OmniFold} (dashed) and Profile AUSSIE (dotted); the dash-dotted line marks
$\theta_{\text{data}}=\resultGaussThetaTrue$. The horizontal axis is the fraction of each
method's training, in epochs for Profile RAN and Profile AUSSIE and in iterations for Profile
\textsc{OmniFold}. Lines show the mean over
two independent trainings per value and error bands show one standard deviation.}
\label{fig:gauss-theta-init}
\end{figure}

To test whether the profiled nuisance parameter depends on its starting point,
we repeat the Gaussian study of Section~\ref{sec:gauss} from six initial
values $\theta_\text{init}\in\{1.0,1.2,1.4,1.6,1.8,2.0\}$, which bracket
$\theta_{\text{data}}=\resultGaussThetaTrue$ from both sides, with two
independently initialized trainings per value. 
Figure~\ref{fig:gauss-theta-init} shows the resulting trajectories. Profile RAN reaches the same
value from every starting point within the first $3\%$ of training, well inside its search phase,
and is fixed at $\widehat\theta=1.53$--$1.56$, as in the main text. Profile \textsc{OmniFold},
started from the nearest points of its grid, converges from every starting point to one of the
two grid points next to $\theta_{\text{data}}$ within its ten iterations. Profile AUSSIE reaches
$\widehat\theta=1.47$--$1.53$ from the starting points below $\theta_{\text{data}}$, but from those
above it $\theta$ descends more slowly, and the selected epoch comes before it has settled, so
that $\widehat\theta$ remains at $1.57$--$1.64$.

\section{Technical Derivations}
\label{app:proofs}

\subsection{\texorpdfstring{$\boldsymbol{w}$-Function from Classifier}{w-Function from Classifier}}

The two expectations in Equation~\eqref{eq:w-func-loss} are taken over the
densities
\begin{equation}
\begin{aligned}
p_1(x,y,\theta) &= q(y| x,\theta)\,q(x)\,q(\theta),\\
p_0(x,y,\theta) &= q(y| x)\,q(x)\,q(\theta),
\end{aligned}
\end{equation}
the second because $\theta$ is drawn independently of $(x,y)$, so that $y$
follows the marginal response of Equation~\eqref{eq:qprior}. Writing
$s=w/(1+w)\in[0,1]$, the loss is
$\mathcal{L}_\text{BCE}=-\int\big[p_1\log s+p_0\log(1-s)\big]$, which is
minimized pointwise by $s=p_1/(p_1+p_0)$. Hence
\begin{equation}
w=\frac{s}{1-s}=\frac{p_1}{p_0}=\frac{q(y| x,\theta)}{q(y| x)},
\end{equation}
in which $q(x)$ and $q(\theta)$ cancel. \hfill$\square$

\subsection{RAN Reweighting Consistency}

At the population level the inner game of
Equation~\eqref{eq:ran-objective} maximizes the KR-dual estimate of
$W_1(\qt,p)$ over a $1$-Lipschitz critic, so
$\sup_{\lVert c\rVert_{\text{Lip}}\le1}\mathcal{L}[\nu,c]=W_1(\qt,p)$.
As $W_1$ is a metric, the outer minimization over $\nu$ reaches zero exactly
when $\qt(y)=p(y)$. If the response is correctly specified,
$q(y| x)=p(y| x)$, then $\qt(y)=\int p(y| x)\nu(x)q(x)\, \dd x$
equals $p(y)=\int p(y| x)p(x)\, \dd x$ for $\nu(x)=p(x)/q(x)=\nu^{\star}(x)$
whenever the particle-level supports overlap. The population minimizer
therefore recovers $\nu^{\star}$, mirroring the fixed point of the \textsc{OmniFold}
EM iteration.

\subsection{Profile RAN: Population Minimum}

With $q(y| x)$ as the $\theta$-independent Simulation response of Equation~\eqref{eq:qprior}, we write $w(y,x,\theta)=q(y| x,\theta)/q(y| x)$ and evaluate
$\nu(x)w(y,x,\theta)$. The effective push-forward density
is
\begin{equation}
\begin{aligned}
    \qt_\theta(y) &= \int w(y,x',\theta)\,\nu(x')\,q(x',y)\,\dd x'\\
&= \int q(y| x',\theta)\,\nu(x')\,q(x')\,\dd x',
\end{aligned}
\end{equation}
using $q(x',y)=q(y| x')q(x')$ and
$w(y,x',\theta)q(y| x')=q(y| x',\theta)$.
For each fixed $\theta$, $W_1(\qt_\theta,p)-\log p_0(\theta)$ is a RAN game in $(\nu,c)$ with
effective weights in place of $\nu$; by the previous subsection its inner value is
$W_1(\qt_\theta,p)\ge0$. Since the Data response is
$p(y| x)=q(y| x,\theta_{\text{data}})$, the choice $\theta=\theta_\text{data}$ and
$\nu(x)=p(x)/q(x)$ gives $\qt_\theta(y)=\int p(y| x)\,p(x)\,\dd x=p(y)$, hence $W_1=0$, the
global minimum of Eq.~\eqref{eq:pran-population} without a prior. Any other minimizer
$(\nu',\theta')$ also satisfies $\qt_{\theta'}=p$. If the response family is identifiable from
the detector-level Data, i.e. $\int q(y| x,\theta')\,\nu'(x)\,q(x)\,\dd x=p(y)$ implies
$\theta'=\theta_\text{data}$, the minimizer in $\theta$ is unique. With a prior, it balances
$W_1$ against $-\log p_0(\theta)$. For the gradient, write
$\langle f\rangle_\theta=\sum_i \nu(x_i)w(y_i,x_i,\theta)f(y_i,x_i)/\sum_i \nu(x_i)w(y_i,x_i,\theta)$
over the Simulation. Then
$\partial_\theta\langle c\rangle_\theta=\langle c\,\partial_\theta\log w\rangle_\theta
-\langle c\rangle_\theta\langle\partial_\theta\log w\rangle_\theta$, which together with the
prior term is Eq.~\eqref{eq:pran-theta-grad}; since the Data term of Eq.~\eqref{eq:pran-objective}
does not depend on $\theta$, we have the result as required. \hfill$\square$

% \clearpage

\bibliography{tilman,main}

\end{document}